%% file: main.tex
\documentclass[envcountsame,envcountsect,runningheads]{llncs}
\usepackage{fullpage}
\usepackage[T1]{fontenc}
\usepackage{lmodern,microtype}
\usepackage{amsmath,amssymb,mathtools}
\usepackage{booktabs,enumitem,etoolbox,needspace}
\usepackage[boxruled,vlined,linesnumbered]{algorithm2e}
\usepackage[noadjust]{cite}
\usepackage{url,xcolor}
\usepackage{tikz}
\usetikzlibrary{arrows.meta}
\usepackage[pdfusetitle,pdfpagelabels=true,pagebackref]{hyperref}
\usepackage[figure]{hypcap}
\usepackage{bookmark}
\usepackage[capitalise,noabbrev,nameinlink]{cleveref}

\ifdefined\pdfglyphtounicode
  \InputIfFileExists{glyphtounicode-cmex.tex}{}{}
\fi

\hypersetup{
  linktoc=page,
  pdfpagemode=UseNone,
  colorlinks,
  linkcolor={red!50!black},
  citecolor={blue!50!black},
  urlcolor={blue!80!black},
  pdfsubject={Uniform-distribution learning with nonadaptive membership queries},
  pdfkeywords={Agnostic learning, membership queries, DNF formulas, random restrictions}
}
\renewcommand*{\backref}[1]{}
\renewcommand*{\backrefalt}[4]{%
  \ifcase #1
    (Not cited.)%
  \or
    (Page~#2.)%
  \else
    (Pages~#2.)%
  \fi
}

\makeatletter
\let\l@title\@gobbletwo
\let\l@author\@gobbletwo
\renewcommand*\l@section[2]{%
  \addvspace{.6\baselineskip}%
  \@dottedtocline{1}{0pt}{2em}{\bfseries #1}{#2}}
\renewcommand*\l@subsection{\@dottedtocline{2}{2em}{2.5em}}
\makeatother

\AtBeginEnvironment{tabular}{}
\SetAlgoCaptionSeparator{.}
\IncMargin{0.5em}
\DontPrintSemicolon

\AddToHook{cmd/@spthm/before}{\Needspace{3\baselineskip}}
\AtEndEnvironment{proof}{\qed}

\newcommand{\AC}{\mathsf{AC}^{0}}
\newcommand{\A}{\mathcal A}
\newcommand{\F}{\mathbb F_2}
\newcommand{\E}{\mathbb E}
\newcommand{\eps}{\varepsilon}
\newcommand{\poly}{\operatorname{poly}}
\newcommand{\err}{\operatorname{err}}
\newcommand{\opt}{\operatorname{OPT}}
\newcommand{\sgn}{\operatorname{sgn}}
\newcommand{\clip}{\operatorname{clip}}
\newcommand{\Line}{\mathsf{Line}}
\newcommand{\ip}[2]{\langle #1,#2\rangle}
\newcommand{\powtwo}[1]{2^{\lceil\log(#1)\rceil}}

\title{Efficient Agnostic Learning of DNFs with Queries}
\titlerunning{Efficient Agnostic Learning of DNFs}
\author{Alexandru Gheorghiu}
\authorrunning{A.\ Gheorghiu}
\institute{IBM Research \\ \href{mailto:agheorghiu@ibm.com}{agheorghiu@ibm.com}}
\date{}

\begin{document}
\maketitle
\sloppy

\input{sections/abstract}

\begin{center}
\setlength{\fboxsep}{7pt}
\fbox{\parbox{\dimexpr\linewidth-2cm-2\fboxsep-2\fboxrule\relax}{%
  \small\textbf{AI Usage Statement.}
  The main result was derived by OpenAI's \mbox{GPT Astra 6.3}. While working on a separate result the author asked Astra about the efficiency of learning $\AC$ circuits. After Astra provided an overview of existing approaches, the author then asked whether it could come up with a polynomial-time algorithm. In response, Astra devised the Cartesian grid approach and the $\AC$ learning result from this paper. The author then realized the implication of this for agnostically learning DNFs and, through subsequent interactions with Astra, wrote this paper. The author takes full responsibility for the results. \vspace{0.1in} \\
  \small\textbf{Lean proofs.} All results in the paper have accompanying Lean proofs which can be found at this link: \href{https://github.com/agheorghiu/Agnostic-DNF-Lean-Proofs}{https://github.com/agheorghiu/Agnostic-DNF-Lean-Proofs}.
  }}
\end{center}

\clearpage
\bookmark[level=1,page=\thepage,view=Fit]{\contentsname}
\tableofcontents
\clearpage

\input{sections/results}

\input{sections/overview}
\input{sections/preliminaries}
\input{sections/grid}
\input{sections/margin}
\input{sections/potential}
\input{sections/reverse}
\input{sections/descriptions}
\input{sections/implementation}

\input{sections/local}
\input{sections/reconstruction}
\input{sections/restrictions}
\input{sections/agnostic}
\input{sections/realizable}
\input{sections/discussion}
\input{sections/parities}
\input{sections/sparse}

\Needspace{5\baselineskip}
\phantomsection
\addcontentsline{toc}{section}{\refname}
\bibliographystyle{alpha}
\begingroup
\linespread{0.93}
\bibliography{references,optimality/fourier-references}
\endgroup

\clearpage
\appendix
\renewcommand*{\theHsection}{\Alph{section}}
\input{sections/grid-size}
\clearpage
\input{optimality/fourier-lower-bound}
\end{document}

%% file: sections/abstract.tex
\begin{abstract}
\setlength{\parindent}{1.5em}
We consider the task of agnostically learning $s$-term DNFs with membership queries up to error $\varepsilon > 0.$ Our main result is an algorithm that runs in time $n^{O(\log n / \log\log n)}$ when $s=n$ and $\varepsilon = 1/n$. This improves over the prior best result of $n^{O(\log n \log\log n)}$ in the same regime, as well as over the $n^{O(\log n)}$ runtime one would get from using the Fourier approximation of Mansour's conjecture. In fact, we observe that certain DNFs require $n^{\Omega(\log n)}$ parities in any global Fourier approximation, so that even listing the parities would take longer than our algorithm.

Furthermore, for constant or even inverse-polylogarithmic error, our algorithm runs in \emph{polynomial time}, partially resolving the question posed by Gopalan, Kalai and Klivans (COLT 2008) on the existence of efficient agnostic learners for DNFs. 

Our main idea is that instead of searching for a global approximation to a DNF, we approximate it on different random restrictions separately and then combine these approximations to make predictions on the entire Boolean cube. To do so, we partition the variables into blocks and sample a collection of assignments to each block. The Cartesian product of these collections forms what we call a \emph{Cartesian grid}, which is then used to make predictions. By bounding the loss in correlation with a fixed DNF one block at a time, we show that the final predictor's error is at most $\eps$ above that of the best $s$-term DNF. We also use this approach to construct faster agnostic learning algorithms for $\AC$ circuits.
\end{abstract}

%% file: sections/results.tex
\section{Introduction}\label{sec:results}

Learning disjunctive normal form (DNF) formulas has been a central problem in computational learning theory since Valiant's introduction of the PAC model~\cite{Valiant}. A DNF specifies a number of conditions, any one of which suffices for an example to be positive. Each condition, called a \emph{term}, is a conjunction of literals (variables or their negations). One reason for the interest in DNFs is that they capture other natural learning problems. A decision tree, for instance, has a DNF with one term for each accepting leaf: simply take the conjunction of the conditions along the path to that leaf. Decision trees are efficiently learnable~\cite{GKK}, however they can fail to compactly represent DNFs. Consider the DNF $(x_1\wedge x_2)\vee\cdots\vee(x_{2s-1}\wedge x_{2s})$. Any decision tree computing it must have at least $2^s$ leaves. Indeed, a rejecting path must find a zero in every pair, so the $2^s$ inputs with exactly one zero per pair must reach distinct leaves.

The main difficulty in learning DNFs is computational. There are at most $2^{O(ns)}$ DNFs with at most $s$ terms on $n$ variables. By a union bound, $O(ns/\eps^2)$ independent labeled examples suffice to estimate the error of \emph{every} such DNF to within $\eps$ with high probability. But how can we efficiently find a good predictor without examining all these formulas?

For starters, suppose we wish to learn a DNF whose terms have width at most $w$, i.e., each contains at most $w$ literals. There is a simple algorithm for this case due to Valiant~\cite{Valiant}. First, enumerate all $\sum_{i=1}^w 2^i\binom{n}{i}$ nonempty terms of width at most $w$. On seeing a negative example, eliminate every term it satisfies. All the terms of the unknown DNF will survive this process. After sufficiently many random examples the disjunction of the surviving terms makes few errors with high probability. For constant $w$ this is a polynomial-time algorithm.

What about learning DNFs with no restriction on width? We can first ask how much we lose by simply learning the best-fit DNF having width at most $w.$ Under the uniform distribution a term on $w$ distinct variables is satisfied with probability $2^{-w}$. Thus, for an $s$-term DNF, we can discard all terms wider than $\lceil\log(s/\eps)\rceil$ at a cost of at most $\eps$ in error. For polynomial-size DNFs and constant error this leaves us with logarithmic width and so the runtime is quasipolynomial, $n^{O(\log n)}$.

Linial, Mansour, and Nisan~\cite{LMN} pioneered the use of Fourier analysis in learning Boolean functions. They showed that by estimating low-degree Fourier coefficients, i.e., correlations with parities of small sets of bits, one can learn even polynomial-size constant-depth circuits in quasipolynomial time from uniformly random examples.

What if the learner can request the label of any input of its choice? Such a request is called a \emph{membership query}. Kushilevitz and Mansour~\cite{KM} showed how to use membership queries to find, in polynomial time, all parities having noticeable correlation with the unknown function. This suffices to learn decision trees.

In a celebrated result, Jackson~\cite{Jackson} combined this search procedure with boosting to learn arbitrary DNFs under the uniform distribution in time polynomial in $n$, $s$, and $1/\eps$. A key observation behind Jackson's \emph{Harmonic Sieve} is that under \emph{any} distribution on inputs, some parity or its negation predicts an $s$-term DNF with advantage $\Omega(1/s)$ over random guessing. This allows the algorithm to find one weak predictor after another, each time reweighting the examples according to the predictions so far.

\subsection{Agnostic learning}

In the preceding discussion, we assumed that the labels were generated by an unknown DNF. In practice, however, the data might not admit such a simple representation. The \emph{agnostic learning} model of Kearns, Schapire, and Sellie~\cite{KSS}, captures this setting by making no assumptions about how the labels are generated. As such, the goal in agnostic DNF learning is to predict nearly as well as the best DNF of a given size.

Notice that using the approaches mentioned above no longer works. A single positive example mislabeled as negative can cause the elimination algorithm to discard a term that accounts for many positive examples. Jackson's approach also runs into a difficulty: reweighting can concentrate much of the probability on the inputs where the DNF disagrees with the labels. For example, suppose that under the reweighted distribution a parity agrees with the DNF on $55\%$ of the examples. Suppose the DNF gets $5\%$ of all labels wrong, always on examples where the parity agrees with it. The parity then agrees with the observed labels $55\%-5\%=50\%$ of the time, losing its entire advantage over random guessing.

To describe the agnostic model more precisely, let us fix some notation. Let $x$ be uniform on $\{0,1\}^n$ and $Y\in\{-1,1\}$ its label, with $+1$ denoting true. If $F$ is the $\{0,1\}$-valued indicator of a formula, we call $2F-1$ its \emph{sign}. The labels may be given by an arbitrary Boolean function of $x$ or may be stochastic. In the latter case each query at $x$ returns a fresh independent draw from the conditional distribution of $Y$ given $x$. For a hypothesis $H:\{0,1\}^n\to\{-1,1\}$ and a class $\mathcal C$ of such functions, write
\[
   \err(H)=\Pr[H(x)\ne Y],\qquad
   \opt_{\mathcal C}=\min_{C\in\mathcal C}\err(C).
\]
The learner must output, with probability at least $1-\delta$, a hypothesis $H$ satisfying $\err(H)\le\opt_{\mathcal C}+\eps$ on fresh examples. The hypothesis need not belong to $\mathcal C$ (this is referred to as \emph{improper learning}). When $Y$ is itself a function in $\mathcal C$, we recover the \emph{realizable} learning problem discussed above.

In 2008, Gopalan, Kalai, and Klivans (GKK)~\cite{GKK} gave a polynomial-time algorithm for agnostically learning decision trees with membership queries under the uniform distribution. In view of Jackson's result, they posed the following question at COLT that year~\cite{GKKquestion}:
\begin{center}
\emph{Can one agnostically learn $s$-term DNFs under the uniform distribution\\ using membership queries in time polynomial in $n$, $s$, and $1/\eps$?}
\end{center}
\noindent We give a positive partial answer: our algorithm agnostically learns DNFs from membership queries in polynomial time for every constant $\eps$ and even for $\eps$ inverse-polylogarithmic in $n+s$. To our knowledge, this is the first instance of a polynomial-time agnostic learner for DNFs with vanishing excess error. Achieving polynomial time for $\eps = 1/n$ remains open.

\subsection{The connection with Mansour's conjecture}\label{sec:mansour}

A natural starting point would be to try to extend the GKK algorithm to DNFs. Their algorithm solves a regression problem over linear combinations of parities. Suppose every function in $\mathcal C$ has such an approximation with average absolute error at most $\eps/2$ and sum of absolute coefficients at most $M$. Then one can agnostically learn $\mathcal C$ in time polynomial in $M$, $n$, and $1/\eps$ for constant confidence~\cite[Theorem~16]{GKK}. GKK allow average absolute error up to $2\eps/3$, so our choice of $\eps/2$ suffices. Given the bound $M$, the learner uses membership queries to discover the relevant parities.

To see why this works for decision trees, write $\chi_S(x)=(-1)^{\sum_{i\in S}x_i}$ for the parity on $S\subseteq[n]=\{1,\ldots,n\}$. Each term defines a \emph{subcube} of the Boolean hypercube, consisting of all inputs satisfying that term. For example, $x_1\wedge\neg x_2$ defines the subcube obtained by fixing $x_1=1$ and $x_2=0$ and allowing all remaining variables to vary freely. Its indicator is
\[
     \frac{1-\chi_{\{1\}}(x)}{2}\,\frac{1+\chi_{\{2\}}(x)}{2}
     =\frac{1}{4}\big(1-\chi_{\{1\}}(x)+\chi_{\{2\}}(x)
                         -\chi_{\{1,2\}}(x)\big).
\]
The absolute values of the coefficients sum to one, as they do for any term on distinct variables. Since each input reaches exactly one leaf, the tree is the sum of its leaf indicators weighted by their labels. Thus we can take $M$ to be the number of leaves~\cite{KM}. For a DNF the subcubes can overlap. Adding the term indicators gives the \emph{number} of terms satisfied, which can be as large as $s$ on a positive example. Thresholding this sum at $1/2$ gives the right answer, but what can we say about its Fourier coefficients after thresholding?

This is where a conjecture of Mansour~\cite{Mansour94} comes in. The parities form an orthonormal basis under the uniform distribution, so a DNF with values in $\{-1,1\}$ has a Fourier expansion
\[
     C=\sum_{S\subseteq[n]}\widehat C(S)\chi_S,\qquad
     \widehat C(S)=\E_x C(x)\chi_S(x),\qquad
     \sum_S\widehat C(S)^2=1 .
\]
Mansour conjectured that for any $s$-term DNF and $0<\zeta\le1/2$, just $(2s)^{O(\log(1/\zeta))}$ coefficients account for all but $\zeta$ of the \emph{Fourier mass}, the sum of the squared coefficients. Keeping only these coefficients gives mean squared error at most $\zeta$ by Parseval's identity, hence average absolute error at most $\sqrt\zeta$. By Cauchy--Schwarz their absolute values sum to at most the square root of their number. Taking $\zeta=\eps^2/4$ would therefore give polynomial-time agnostic learning for constant $\eps$~\cite{GKK,GKKquestion}. Even assuming the conjecture, however, for $s=n$ and $\eps=1/\log n$ this argument gives only $n^{O(\log\log n)}$ time.

Unconditionally, Mansour's concentration bound~\cite{Mansour95} gives time $\poly(n)\,s^{O(\log\log(4s))}$ at constant excess error. Stronger bounds are known for random DNFs~\cite{KLW} and for DNFs in which each variable occurs in few terms~\cite{LT,WP,GS}. We compare the latter bounds with our results in \cref{sec:related-work}.

\subsection{Our results}

Our starting point is to ask whether we even need a single approximation to a DNF on the entire Boolean hypercube. One particularly useful property of DNFs is that they simplify considerably under random restrictions. Indeed, fixing most of the variables at random eliminates any term in which even one literal is set to false, and typically leaves few variables in the surviving terms. While the labels themselves can remain arbitrarily complicated, this simplification allows us to construct, from relatively few queries, a predictor whose correlation with the restricted DNF is close to that of the labels, on average. The difficulty is that a fresh input is unlikely to agree with any of the restrictions on which we made queries. Our key idea is to arrange the queries in a \emph{Cartesian grid}, allowing us to make predictions at a fresh input one block of variables at a time, using the predictions from one step as labels for the next. Crucially, although the restrictions change from one step to the next, we are always trying to preserve correlation with the same DNF. This allows us to bound the overall loss in correlation by simply adding up the losses incurred at each step. This last step is quite general: once we can preserve correlation with a typical random restriction of the best-fit DNF, the analysis of how these correlations are preserved across the grid \emph{makes no further use of the structure of DNFs}. This allows us to apply the same approach to other classes of functions that simplify under random restrictions, including $\AC$ circuits. We give a high-level overview of this approach in \cref{sec:overview}, while here we first state the results a bit more formally.

Our algorithms use \emph{nonadaptive} membership queries: all inputs are chosen before any labels are seen. Each query is uniform on $\{0,1\}^n$, though the queries are correlated. The output is a deterministic circuit\footnote{The learner is improper: in the DNF case the circuit need not be an $s$-term DNF (see \cref{sec:overview-discussion}).} with error at most $\opt_{\mathcal C}+\eps$. The \emph{cost} bounds the number of queries, training time, circuit size and worst-case time for one prediction. The learner is given the size, denoted $s$, or width bound (as well as the depth when we consider learning $\AC$ circuits), and $0<\eps,\delta\le1/2$. All guarantees hold with probability at least $1-\delta$.

Write $U=\lceil\log(2s/\eps)\rceil$ for $s\ge1$. All logarithms are base two and $\poly$ denotes a polynomial in its arguments. A conjunctive normal form (CNF) is an AND of clauses, each an OR of literals. Its width is the number of literals in its longest clause.

Our first result gives an efficient learner for DNFs:
\begin{theorem}[Agnostic learning of DNFs]\label{thm:dnf}
Let $\mathcal C$ consist of DNFs with at most $s$ terms on $n$ bits. There is an agnostic learner with membership queries outputting a hypothesis $H$ such that $\err(H)\le\opt_{\mathcal C}+\eps$, at cost
\begin{equation}\label{eq:dnf}
   \poly(n,\log(1/\delta))\,
   2^{O\left(U\left(1+\frac{\log(1/\eps)}{\log(2U)}\right)\right)}.
\end{equation}
The same holds for CNFs with at most $s$ clauses and for the union of the two classes. Given a width bound $w\ge1$ in place of a size bound, one may replace $U$ by $w+\lceil\log(1/\eps)\rceil$.
\end{theorem}

Take $s=n$. At $\eps=1/\log^c n$ for any fixed $c>0$, we have $U=\Theta(\log n)$ and the fraction in the exponent of \eqref{eq:dnf} is bounded by a constant. Thus we can agnostically learn $n$-term DNFs in polynomial time at inverse-polylogarithmic excess error. If we instead take $\eps=1/\poly(n)$, the running time grows to $n^{O(\log n/\log\log n)}$. Even assuming Mansour's conjecture, the argument in \cref{sec:mansour} would give only $n^{O(\log n)}$ time at this accuracy.
Could sharper Fourier concentration bounds close this gap or even outperform the runtime we obtain? In \cref{app:global-fourier} we show that this is not possible. For every $1/n\le\eps\le1/8$, we construct a DNF in which each variable occurs at most once. Approximating its sign on the full cube with average absolute error at most $2\eps$ requires $n^{\Omega(\log(1/\eps))}$ parities, even with arbitrary coefficients. For suitable labels, even matching the DNF's average absolute loss to within $2\eps$ requires this many parities. Simply listing them takes $n^{\Omega(\log\log n)}$ time at $\eps=1/\log n$ and $n^{\Omega(\log n)}$ time at $\eps=1/n$, exceeding the running time of \cref{thm:dnf} in both cases. This means that there are instances for which our algorithm constructs, in polynomial time, a hypothesis whose Fourier expansion necessarily contains superpolynomially many terms.

Why is the dependence on $\eps$ of particular interest? As Gopalan, Kalai, and Klivans observed~\cite{GKKquestion}, an agnostic learner for depth two gives a weak learner for depth three. To see the idea, suppose the labels are given by an OR of $m$ CNFs and exactly half the inputs are positive. Some CNF accepts at least a $1/(2m)$ fraction of all inputs. Every input it accepts is positive, so its error is at most $1/2-1/(2m)$. An agnostic learner for CNFs with excess error $1/(4m)$ would beat random guessing by $1/(4m)$. Even this small advantage calls for inverse-polynomial accuracy when $m$ is polynomial in $n$.

The technique used for proving~\Cref{thm:dnf}, which we call the \emph{Cartesian grid} and which is explained in the next section, can also be applied to the problem of learning $\AC$ circuits, including at depth higher than three. In this case, we count unbounded fan-in AND and OR gates for size and layers of gates above the literals for depth. Negations can be pushed to the inputs by computing both a gate and its complement, at most doubling the size. $\AC$ comprises all such polynomial-size circuits of constant depth. Write $L=\lceil\log(2s)\rceil$ and $R=\log(2+L)$; constants in $O_d$ may depend on the depth $d$. We first state the result in the realizable setting, where the labels are assumed to have been produced by an $\AC$ circuit of depth at most $d$.

\begin{theorem}[Realizable learning of $\AC$ circuits]\label{thm:main}
Fix $d\ge3$ and suppose the target is computed by a circuit of depth at most $d$ and size at most $s$. There is a learner with membership queries outputting a hypothesis $H$ such that $\err(H)\le\eps$, at cost
\begin{equation}\label{eq:main}
   \poly(n,\log(1/\delta))\,
   2^{O_d\left(U\min\{L^{d-2},\,L^{d-2}/R+L^{1/8}\log(2U)\}\right)}.
\end{equation}
For $s,1/\eps\le n^{O(1)}$ and constant confidence the bound is $2^{O_d(\log^{d-1}n/\log\log n)}$. At depth three this is $n^{O(\log n/\log\log n)}$.
\end{theorem}

\Cref{tab:costs} compares our bounds with earlier results. The previous algorithm for depth three combines Fourier approximation of the CNFs under the top OR with agnostic boosting~\cite{KK,Feldman10}. Arunachalam et al.~\cite{ADGO} also obtained the earlier bounds using independent quantum examples. Our results leave open whether the same improvements can be obtained from independent examples, classical or quantum.

\begin{table}[!h]
\centering
\setlength{\abovecaptionskip}{0.1in}
\setlength{\belowcaptionskip}{0pt}
\small
\begin{tabular}{@{}lll@{}}
\toprule
Problem & Earlier running time & This paper \\
\midrule
Agnostic DNF, constant $\eps$ & $n^{O(\log\log n)}$ & $\poly(n)$ \\
Agnostic DNF, $\eps=1/\log n$ & $n^{O((\log\log n)^2)}$ & $\poly(n)$ \\
Agnostic DNF, $\eps=1/n$ & $n^{O(\log n\log\log n)}$ & $n^{O(\log n/\log\log n)}$ \\
Realizable depth three, $\eps=1/n$ & $n^{O(\log n\log\log n)}$ & $n^{O(\log n/\log\log n)}$ \\
\bottomrule
\end{tabular}
\caption{Running times with membership queries under the uniform distribution, for polynomial size and constant confidence. Earlier bounds are as summarized by Arunachalam et al.~\cite[Table~1]{ADGO}.}
\label{tab:costs}
\end{table}

Finally, we consider agnostic learning of depth-$d$ $\AC$ circuits. In the realizable setting, we can exploit the fact that the output gate is a linear threshold function of its inputs, reducing the problem to preserving correlations with depth-$(d-1)$ circuits. In the agnostic setting, our approach instead requires preserving correlation with the depth-$d$ circuit itself. This additional layer costs us a factor of $\log n$ in the exponent when $s=1/\eps=n$.

\begin{theorem}[Agnostic learning of $\AC$ circuits]\label{thm:agnostic-ac}
Fix $d\ge2$ and let $\mathcal C$ be the class of circuits of depth at most $d$ and size at most $s$. One can achieve $\err(H)\le\opt_{\mathcal C}+\eps$ at cost
\begin{equation}\label{eq:agnostic-ac}
    \poly(n,\log(1/\delta))\,
    2^{O_d\left(U^{d-1}\left(1+\frac{\log(1/\eps)}{\log(2U)}\right)\right)} .
\end{equation}
\end{theorem}

\subsection{Related work}\label{sec:related-work}

Let us compare our results to some recent works on the topic. Wu and Peng recently proved Mansour's conjecture for a restricted class of DNFs called \emph{read-$k$} DNF~\cite{WP}. A DNF is \emph{read-$k$} if each variable occurs in at most $k$ terms (counting both the variable and its negation). For $s$-term DNFs with $k\le s^{c/\log\log s}$ and $c>0$ fixed,~\cite[Theorem~1]{WP} prove Mansour's conjecture by showing that $(2s)^{O(\log(1/\zeta))}$ coefficients capture all but a $\zeta$ fraction of the Fourier mass. Similarly, the work of Gajulapalli and Saraogi~\cite[Theorem~1.5]{GS} obtains $(s/\zeta)^{O(\log(1/\zeta))}$, which agrees up to constants in the exponent for $\zeta\ge1/\poly(s)$. With $\zeta=\eps^2/4$, either bound gives polynomial-time agnostic learning with membership queries for \emph{constant} $\eps$ via GKK~\cite[Theorem~16]{GKK} (see also~\cite[Corollary~1.10]{GS}). As mentioned though, this is for a restricted class of DNFs, unlike our result which works for unrestricted DNFs and maintains the polynomial runtime even for inverse-polylogarithmic error.

Another recent work is that of Correia~\cite{Correia}. Taking $C$ to be the sign of a read-$k$ DNF, $p(S)=\widehat C(S)^2$ and writing $I(C)=\sum_S|S|p(S)$ for its total influence, Correia~\cite[Section~8]{Correia} bounds the Fourier entropy by
\[
   H(p)=\E_{S\sim p}\log\frac{1}{p(S)}=O(I(C)\log\log(4k)).
\]
Thus if $I(C)=O(\log s/\log\log s)$, then $H(p)=O(\log s)$ even for $k=s$. By Markov's inequality, the sets with $p(S)\ge 2^{-H(p)/\zeta}$ carry at least $1-\zeta$ of the Fourier mass. There are at most $2^{H(p)/\zeta}$ such sets, polynomially many for fixed $\zeta$, so GKK again gives polynomial-time agnostic learning at \emph{constant} excess error.

For arbitrary $k$, combining Correia's weighted moment bound~\cite[Theorem~7]{Correia} with Tal's Fourier tail bound~\cite[Theorem~1]{Tal} gives a running time of $\poly(n)(2s)^{O(\log\log(4k)\log(1/\eps))}$ via GKK.%
\footnote{By Tal's bound, the mass above degree $D=O(\log(2s)\log(1/\zeta))$ is at most $\zeta/2$. With $a=1/(4+\log k)$, Correia's bound gives $M=\sum_{|S|\le D}p(S)^{3/4}\le1+(16/a)^D$ since $(1+a)/2\le3/4$. Discarding the remaining sets with $p(S)<(\zeta/(2M))^4$ loses at most another $\zeta/2$ in mass and leaves at most $(2M/\zeta)^4$ coefficients.}
Consider the inverse-polynomial accuracy relevant to depth three, say $s=n$ and $\eps=1/n$. Setting $k=n$ here or in the general bounds of Wu and Peng~\cite{WP} and Gajulapalli and Saraogi~\cite{GS} yields $n^{O(\log n\log\log n)}$ time. For $k\le n^{c/\log\log n}$, the latter two bounds improve to $n^{O_c(\log n)}$. In contrast, for arbitrary $n$-term DNFs, our \cref{thm:dnf} gives $n^{O(\log n/\log\log n)}$ time at $\eps=1/n$ and polynomial time at $\eps=1/\log^c n$ for any fixed $c>0$.

For $1/n\le\eps\le1/8$, approximating a DNF sign to average absolute error $2\eps$ can require spectral norm (the sum of the absolute Fourier coefficients) $n^{\Omega(\log(1/\eps))}$. For general DNFs this follows from the construction in the proof of De et al.~\cite[Theorem~5.9]{DETT}. In \cref{app:global-fourier} we explain this implication and give a monotone read-once DNF for which the same bound holds even for agnostic regression against suitable labels.

In \cref{sec:descriptions} we adapt an idea of Gajulapalli and Saraogi~\cite[Lemma~2.8]{GS}: a short list of patterns suffices to identify where an approximation may err. The alternative construction in \cref{sec:sparse} uses the signed-literal argument of Wu and Peng~\cite[Lemma~13]{WP}. In both cases the approximation can vary with the restriction. The Cartesian grid lets us combine the resulting predictions without having to find a single set of parities that approximates the DNF on the entire cube.

Servedio and Tan~\cite[Lemma~3]{ST} use random restrictions to reduce exact learning with equivalence queries to learning simpler functions on subcubes. Chen et al.~\cite[Section~6.1]{CFPS} use the same idea to learn depth-three circuits online. Both choose a random set of free variables and run a separate learner for each fixing of the remaining variables. In our agnostic setting, we query a sampled Cartesian grid and use predictions for one block as labels for the next, tracking the loss in correlation with the same DNF throughout.

%% file: sections/overview.tex
\section{Technical Overview}\label{sec:overview}

In this section we give an overview of the techniques used to prove the main results. For simplicity, suppose the labels are given by an arbitrary function $y:\{0,1\}^n\to\{-1,1\}$. Consider the best $s$-term DNF for predicting $y$. As in the introduction, we can discard its terms wider than $w=\lceil\log(2s/\eps)\rceil+2$ at a cost of at most $\eps/2$ in error. It suffices to come within $\eps/2$ of the resulting DNF $C$, our \emph{comparator}, without knowing any of its terms.

\subsection{Learning on a random restriction}

Our starting point is to partition the variables into $b$ blocks and fix all but one block to uniformly random values. A term of $C$ disappears as soon as one of its literals is set to false. Even for the surviving terms we need only consider the literals in the free block. However, since $y$ can be an arbitrary function, we don't have a similar guarantee for it. This means that even if $C$ reduces to a single literal, the labels on this subcube can be arbitrarily complicated.

What information about $y$ should we try to retain? For any sign hypothesis $H$ we have
\[
     \err(H)=\frac{1-\ip{y}{H}}2,\qquad
     \ip{f}{h}=\E_x f(x)h(x).
\]
We call $\ip{f}{h}$ the \emph{correlation} of $f$ and $h$. All norms and averages on the cube $\F^n=\{0,1\}^n$ use the uniform distribution. In particular, $\ip{C}{y}$ tells us how well $C$ predicts the labels. Our first goal is to preserve this correlation. Using only the labels we query, we seek an efficiently evaluable \emph{reconstruction} $\mathcal H(y):\F^n\to[-1,1]$ satisfying
\[
       \E\big|\ip{C}{y}-\ip{C}{\mathcal H(y)}\big|\le\rho ,
\]
where the expectation is over the learner's randomness.

On a subcube where $C$ reduces to the literal $x_i$, for example, its correlation with $y$ is half the difference between the mean labels on the two halves $x_i=1$ and $x_i=0$. We could replace each label by the mean on its half and preserve this correlation exactly. Since we do not know $i$, we can ask to match correlations with \emph{all} the literals. More generally, we will specify a family of functions, called \emph{tests}, whose correlations determine, up to a small error, the correlation with a typical restriction of $C$.

Before choosing the tests, let us address a more immediate difficulty. Fixing $n-k$ bits leaves only a $2^{-(n-k)}$ fraction of the cube. How can reconstruction on such a small subcube help us predict on a fresh input?

\subsection{The Cartesian grid}

With two blocks of variables we can arrange the labels in a matrix. An assignment to the first block selects a row $r$, and an assignment to the second selects a column $c$. Write $x=(r,c)$ for the test input, the point at which we wish to predict $y(r,c)$. We would like a few labels in row $r$, but we do not know $r$ during training. The idea is to predict the labels we need by working down the columns.

\paragraph{Predicting on one line.}
Each row or column is a \emph{line}. A function $h$ on a line depends on just one block of bits. From a few sampled values of $h$, a \emph{line procedure} builds a \emph{predictor}: a function $v$ with values in $[-1,1]$ that we can evaluate anywhere on the line. We want $v$ to have nearly the same correlations as $h$ with the tests from the previous subsection. At individual points, $v$ and $h$ may differ substantially.

The procedure starts with $v=0$ and uses the samples to look for systematic errors. For example, let $Q$ indicate that the first bit of the block is $1$. If $\ip{h-v}{Q}>0$, then $v$ is too low on average on that half of the line. One possible correction is to raise $v$ there, capping it at $1$. \Cref{sec:overview-search} explains how we find such corrections.

\paragraph{Training: query a rectangle.}
Once the blocks are fixed, we run two independent copies of the line procedure, one per block. In \cref{fig:cartesian-grid}, the first draws a random list of row indices $r_1,r_2,r_3$ and the second draws a random list of column indices $c_1,c_2$. Each index is uniform over assignments to its block. Within a list, indices may be correlated or repeated. We use short lists here to illustrate the computation; \cref{sec:overview-queries} discusses how many samples we need. Before seeing the test input, we query the six labels $y(r_i,c_j)$ and store them along with the random choices of both procedures.

\input{sections/cartesian-grid}

\paragraph{Prediction: two columns, then one row.}
Write $\Line_1$ and $\Line_2$ for the two procedures with their random choices fixed. Each takes the list of values in brackets and returns a predictor. In each sampled column $c_j$, we use the three stored labels to build a predictor $G_1(\cdot,c_j)$ and evaluate it at the test row $r$:
\[
  G_1(r,c_j)=\Line_1[y(r_1,c_j),y(r_2,c_j),y(r_3,c_j)](r),
  \qquad j=1,2 .
\]
We use these two predictions at $c_1,c_2$ to build a predictor $G_2(r,\cdot)$ for row $r$. Evaluating it at the test column $c$ gives
\[
  G_2(r,c)=\Line_2[G_1(r,c_1),G_1(r,c_2)](c).
\]
This takes no further label queries, even if we never sampled row $r$ or column $c$.

Earlier work on dyadic prediction also uses predictions along one axis as training labels along the other when both the row and the column are new. Schrynemackers et al.~\cite[Figure~4]{SWBG} use tree-based models for the two steps, and Pahikkala et al.~\cite[Algorithm~1]{PSAABW} use kernel ridge regression.

\paragraph{Why can we use predictions as data?}
Imagine applying $\Line_1$ to \emph{every} column of $y$ with the same three rows and the same random choices. This defines a matrix $G_1$ independently of all the random choices of $\Line_2$, including $c_1,c_2$. Even if the two predictions differ from $y(r,c_1)$ and $y(r,c_2)$, they are the \emph{exact} answers to the queries of $\Line_2$ on the fixed row $G_1(r,\cdot)$. Applying $\Line_2$ to every row of $G_1$ defines $G_2$. The learner never needs to construct either matrix in full.

\paragraph{More than two blocks.}
For each of the $b$ blocks, independently draw a list $A_j$ of $\kappa$ assignments. Query $y$ on the Cartesian product $A_1\times\cdots\times A_b$. Each query is uniform, but the queries are correlated. For example, inputs in one column agree on all $k$ bits of the second block, an event of probability $2^{-k}$ for two independent uniform inputs.

Given $x=(x^{(1)},\ldots,x^{(b)})$, fix any choice of indices from $A_2,\ldots,A_b$. The $\kappa$ stored labels obtained by varying the first index give a predictor for the first block. Evaluate it at $x^{(1)}$ to replace these $\kappa$ values by one. Do this for every choice of the remaining indices, then repeat with the second block, and so on. With three blocks the array sizes are $\kappa^3\to\kappa^2\to\kappa\to1$.

\paragraph{How do the errors accumulate?}
An error in one entry of $G_1$ can affect an entire row of $G_2$. To see why the losses in correlation with $C$ simply add, we track how this correlation changes as we process each block.

Call the subcube obtained by varying block $j$ and fixing the other blocks to $z$ a \emph{line} in direction $j$, and write $f_{j,z}$ for the restriction of $f$ to this line. Starting with $G_0=y$, define $G_j$ on the whole cube by applying the $j$th procedure to every line of $G_{j-1}$ in direction $j$, with fresh randomness shared by these lines. The grid returns $G_b(x)$ on input $x$, so $\mathcal H(y)=G_b$. Thus
\[
 \ip{C}{y-G_b}
   =\sum_{j=1}^b \ip{C}{G_{j-1}-G_j}
   =\sum_{j=1}^b \E_z
        \ip{C_{j,z}}{(G_{j-1})_{j,z}-(G_j)_{j,z}} .
\]
The same unknown DNF occurs in every summand. It therefore suffices to bound the expected absolute change in correlation on \emph{one random line} in each direction by $\rho/b$. The losses add, even if the procedure fails on many individual lines. As in the matrix example, the input on this line is fixed before we draw the random bits for direction $j$. Finally, assigning each variable independently to a uniform block and choosing $z$ uniformly gives exactly the usual random restriction: each bit independently stays free with probability $1/b$ and otherwise receives a fair value.

\subsection{From reconstruction to agnostic learning}

Can we predict $y$ simply by taking the sign of its reconstruction? If $y=C$, this works: a $[-1,1]$-valued function $v$ with $\ip{C}{v}$ close to one must have the right sign on most inputs. For arbitrary $y$, knowing that $\ip{C}{v}=\ip{C}{y}$ tells us surprisingly little about $\ip{y}{v}$. Suppose, for instance, that $C=+1$ and $y$ is negative on a quarter of the cube. A sign $v$ that is negative on a disjoint quarter has exactly the same correlation with $C$ as $y$ does. Yet its error is $1/2$, twice that of $C$.

Our solution is to use the grid repeatedly. The first grid reconstructs $y$, giving us a score $V_1=\mathcal H_1(y)$. At each point on the second grid we average the score and the label. The function we now want to reconstruct, $(V_1+y)/2$, can take fractional values.

The grid already handles such values: in the matrix example, the row procedure receives the two real-valued predictions from the columns. In fact, the same construction and correlation guarantee apply to any fixed function $g:\F^n\to[-1,1]$ in place of $y$.

In round $a$ we predict using the current score $V_{a-1}$ and then add $y$ to it. We divide by $a$ to keep the input to the grid in $[-1,1]$ and rescale after reconstruction:
\[
    V_0=0,\qquad
    g_a=\frac{V_{a-1}+y}{a},\qquad V_a=a\mathcal H_a(g_a).
\]
We can draw all the grids independently before seeing any labels. Since $g_a$ depends only on $y$ and the earlier grids, it is independent of the grid used by $\mathcal H_a$. To fill grid $a$, we evaluate $V_{a-1}$ at its points and use the labels we queried there. Once we have stored these values of $g_a$, evaluating $V_a$ requires only grid $a$.

Why should any of these scores yield a good prediction? Adding $y$ contributes $\ip{C}{y}$ to the correlation with $C$, and reconstruction loses at most $a\rho$ in expectation. Thus after $T$ rounds,
\[
     \E\ip{C}{V_T}\ge T\ip{C}{y}-\rho\sum_{a=1}^T a .
\]
Since $\ip{C}{V_T}\le\E_x|V_T(x)|$, a good comparator forces the average magnitude of the score to grow. Here is the connection to prediction: whenever $|t|\ge1$, adding a label to $t$ increases its magnitude by one if $\sgn(t)$ was correct and decreases it by one otherwise. Two things complicate this argument: scores near zero, and the possibility that reconstruction itself increases their magnitudes.

To handle scores near zero we smooth the absolute value, a standard idea in online learning~\cite{Online}. Define
\[
    q(t)=\clip(t/\lambda),\qquad
    \Phi(t)=\int_0^t q(s)\,ds,\qquad
    \mathcal P(V)=\E_x\Phi(V(x)),
\]
where $\clip$ truncates to $[-1,1]$. Our prediction $q(V)$ is the slope of $\Phi$ at the current score. The function $\Phi$ is quadratic for $|t|\le\lambda$ and equals $|t|-\lambda/2$ outside this interval. Thus $\mathcal P(V)\ge\ip{C}{V}-\lambda/2$. Since $q$ is $1/\lambda$-Lipschitz, adding the labels increases the potential by at most our prediction's correlation with $y$ plus a small error:
\[
   \mathcal P(V+y)-\mathcal P(V)
       \le \ip{q(V)}{y}+\frac{1}{2\lambda}.
\]
To bound the increase due to reconstruction, let $h$ and $v$ be the input and output on a single line in round $a$. Convexity gives
\[
     \E_{\mathrm{line}}[\Phi(av)-\Phi(ah)]
          \le a\ip{v-h}{q(av)} .
\]
The test $q(av)$ on the right is a function of our own prediction. We can therefore check the correlation with it directly. In fact, we require the residual $h-v$ to have small correlation with every threshold of $v$. This suffices since $q(av)$ is the expected sign of $av-\theta$ for $\theta$ uniform in $[-\lambda,\lambda]$. Summing over directions as before bounds the expected increase due to reconstruction by $a\rho$ (\cref{prop:grid}).

Comparing the two bounds on the final potential and dividing by $T$ now gives
\[
    \frac1T\sum_{a=1}^T\E\ip{q(V_{a-1})}{y}
       \ge \ip{C}{y}-
         \left(\frac{\lambda}{2T}+\frac1{2\lambda}+(T+1)\rho\right).
\]
Taking $\lambda$ of order $1/\eps$, $T=\lambda^2$ and $\rho$ of order $\eps^3$, with suitable constants, makes the loss at most $\eps/4$. During training we choose a round uniformly and apply a single uniform threshold in $[-1,1]$ to the prediction $q(V_{a-1})$ of that round. A prediction of $z$ becomes $+1$ with probability $(1+z)/2$, preserving its expectation. Thus the expected error is at most $\err(C)+\eps/8$. We repeat and select a hypothesis using fresh labeled examples. \Cref{sec:potential} gives the details, including the extension to stochastic labels by estimating $y(x)=\E[Y\mid x]$ at the queried inputs.

\Cref{alg:dnf-overview} summarizes the learner for deterministic labels. \Cref{alg:dnf} gives the full algorithm, including the parameter choices.

\begin{algorithm}[!htb]
\caption{Agnostic DNF learning with Cartesian grids (overview)}
\label{alg:dnf-overview}
\KwIn{A term bound $s$, excess error $\eps$, confidence $1-\delta$ and query access to $y:\{0,1\}^n\to\{-1,1\}$.}
Set $w=\lceil\log(2s/\eps)\rceil+2$ and use $b=\Theta(w/\log(2w))$ blocks.\;
Use $\Theta(\eps^{-1}\log(1/\delta))$ trials, each with $T=\lambda^2$ rounds, where $\lambda=\Theta(1/\eps)$.\;
For each trial and round, draw a fresh random partition and a list of assignments for each block.\;
Query $y$ on every grid (the product of its lists) and on an independent validation sample.\;
\For{each trial}{
  Start with the zero score $V_0$.\;
  \For{$a=1,\ldots,T$}{
    At every point $x$ of grid $a$, store $g_a(x)=(V_{a-1}(x)+y(x))/a$.\;
    Reconstruct from this array one block at a time, defining $V_a=a\mathcal H_a(g_a)$.\;
  }
  Draw a uniform round $a\in[T]$ and a uniform threshold $\theta\in[-1,1]$ once for this trial.\;
  Keep the candidate $H(x)=\sgn(\clip(V_{a-1}(x)/\lambda)-\theta)$.\;
}
\Return the candidate with the fewest validation errors.\;
\end{algorithm}

\subsection{How many queries do we need on a line?}\label{sec:overview-queries}

It remains to give the procedure for a single line. With $\kappa$ queries per line the grid has $\kappa^b$ entries. Even $\kappa=n$ would be too expensive as soon as the number of blocks grows with $n$. For $s=n$ and $\eps=1/\log n$ we will achieve
\[
        b=\Theta\!\left(\frac{\log n}{\log\log n}\right),
        \qquad \kappa=(\log n)^{O(1)} .
\]
This gives a polynomial-size grid. Since one prediction uses at most $b\kappa^b$ line computations, we can afford polynomial \emph{time} on each line. Only the number of \emph{queries} per line is raised to the power $b$. To see how we exploit this distinction, write $C=1-2F$, where $F$ is the indicator of the complementary width-$w$ CNF.

\paragraph{Reducing the width.}
When each variable is left free with probability $p=1/b$, a clause of width $w$ has $pw$ free variables on average. We would like to reduce the width to $D$ of order $pw$, just $O(\log\log n)$ in our example. Asking that \emph{every} surviving clause be this narrow would be problematic: a union bound would cost us a factor equal to the number of clauses.

Here it helps to recall that our goal is to preserve a correlation, which is linear in $F$. We can therefore afford to express the restricted CNF as a \emph{signed sum} of narrower CNFs. For instance, suppose a surviving clause is $x_1\vee x_2\vee x_3$ and $F_0$ is the conjunction of the other clauses. The indicator of the formula is
\[
       F_0-\mathbf 1_{\{x_1=x_2=x_3=0\}}\,
                         F_0|_{x_1=x_2=x_3=0}.
\]
The first summand ignores the clause. The second corrects for the unique assignment that violates it, using three clauses of width one.

We expand whenever a surviving clause has at least $D$ free variables. Why should the number of summands be small on average? Fix an ordering of the clauses and process them in reverse order, terminating a branch if the current clause is forced false. In a completed branch the last correction is now identifiable from the final restriction: it is the \emph{first} clause in the original order that is forced false. Restoring the variables fixed by this correction reveals the preceding one. Given the final restriction, we can therefore recover all the clause indices by recording just the positions of the newly fixed variables within each corrected clause.

For a correction fixing $j\ge D$ variables, there are at most $\binom wj\le(ew/D)^j$ choices of positions. The original restriction, with these $j$ variables free, is only $(2p/(1-p))^j$ times as likely as the one with them fixed. For $D\ge64pw$ this more than pays for the positions. \Cref{lem:reverse} sums over all sequences of corrections and bounds the expected number of summands by two, independently of the number of clauses.

\paragraph{Describing a narrow CNF.}
Even a narrow CNF can involve all the variables on the line. We approximate its satisfying set by a disjoint union of regions, each depending on few variables. For $u\ge16D$, \cref{lem:describe} gives at most $2^u$ such regions, all contained in the satisfying set. The probability that a uniform input satisfies the CNF and lies outside their union is at most $2^{-u}$. Each region has a description of length at most $k=2^{36D}u$, measured in literal occurrences. The indicators of these regions are our tests.

View each clause as forbidding one pattern of values. Starting with the whole cube, explicitly exclude forbidden patterns that occur with appreciable probability conditional on the current region. Each exclusion shrinks the region by a definite fraction, so only a bounded number are possible before its measure becomes negligible.

Now consider a remaining forbidden pattern. Its part on the variables already mentioned must itself be rare: dropping the other literals increases its conditional probability by at most $2^D$, since the unmentioned bits are still uniform and independent. From the description so far we can list \emph{all} rare patterns of width at most $D$ on the mentioned variables. If none occurs, every clause is satisfied. The list may also contain patterns unrelated to the CNF, so we cannot simply discard inputs that match a pattern. We partition them according to the first pattern they match and continue inside each part. A bound on the probabilities of these first matches controls the total mass of the small regions we discard along the way~\cite{LWZ,GS}.

Putting the two observations together, on a random line we can write
\[
    C_{j,z}=\sum_i c_iQ_i+e,\qquad
    \E\sum_i|c_i|=O(2^u),\qquad \E\|e\|_1=O(2^{-u}),
\]
where the $Q_i$ are tests of length at most $k$, including constants. If the output $v$ on input $h$ matches the correlations with every such test to within $\eta=2^{-3u}$, then
\[
    |\ip{C_{j,z}}{h-v}|
       \le \eta\sum_i|c_i|+2\|e\|_1 .
\]
On failure the loss is at most two. Allowing failure probability $\eta$ on each line, we get expected loss $O(2^{-u})$ per direction, hence $O(b2^{-u})$ in total. Taking $u$ of order $\log b+\log(1/\eps)$ with $u\ge64D$ makes this at most the $\rho$ required for the score updates. These decompositions enter only the analysis. The learner never sees a clause of $F$.

\subsection{Finding a useful test}\label{sec:overview-search}

How can we match correlations with tests on $k$ variables without trying all $\binom nk$ choices of the variables? Start with $v=0$. If we find any $[-1,1]$-valued function $Q'$ with $\ip{h-v}{Q'}\ge\gamma$, the update
\[
                   v\leftarrow\clip(v+\gamma Q')
\]
decreases $\|h-v\|_2^2$ by at least $\gamma^2$, as one sees by expanding the square~\cite{Feldman12}. Thus there can be at most $1/\gamma^2$ updates. Whenever a test $Q$ detects a discrepancy larger than $\eta$, it suffices to find \emph{some} correlated function, even with a smaller advantage $\gamma=2^{-O(u)}$. We can check thresholds of $v$ directly. The interesting case is a test $Q$ on an unknown set $T$ of at most $k$ variables.

Write $f=(h-v)/2$. Since $Q$ depends only on $T$, its nonzero Fourier coefficients are indexed by subsets of $T$. By Cauchy--Schwarz,
\[
      \frac{\eta^2}{4}<|\ip{f}{Q}|^2
          \le\sum_{S\subseteq T}\widehat f(S)^2 .
\]
We might try to recover $T$ by searching for large Fourier coefficients of $f$. The difficulty is that this mass could be spread over $2^k$ coefficients. The grid can afford a query cost exponential in $u$, but $k=2^{36D}u$ can be much larger.

We use random restrictions a second time, now \emph{within} the line. Leave a set $B$ of variables free, including each variable with probability about $1/k$, and fix the rest to a uniform string $z$. Every parity $\chi_S$ becomes $\chi_{S\cap B}$ up to a sign. When we square a coefficient and average over $z$, the cross terms vanish by orthogonality. Thus for $R\subseteq B$,
\[
        \E_z\widehat{f_{B,z}}(R)^2
            =\sum_{S:\,S\cap B=R}\widehat f(S)^2 .
\]
For example, if $B\cap T=\{i\}$, all the mass on subsets of $T$ containing $i$ contributes to a \emph{single} coefficient, that of $\chi_{\{i\}}$. If this mass is large, we have a good chance of finding $i$ by a parity search on the restricted function.

The same argument lets us find groups of $t$ variables at a time. Take $t$ of order $u/\log(2k)$ so that $k^t\le 2^{O(u)}$. For each $R\subseteq T$ of size at most $t$, the event $B\cap T=R$ has probability at least $2^{-O(u)}$. By repeating the parity search we can list every such $R$ for which the total mass on sets $R\subseteq S\subseteq T$ is appreciable. There are at most $2^{O(u)}$ possible $R$'s, so we can set the threshold low enough that the sets $S$ containing any missed $R$ contribute negligibly to $\ip{f}{Q}$.

How much of $T$ must we recover? For the analysis, start with $I=\varnothing$. Whenever one of the remaining sets $S$ contains $t$ variables outside $I$, add any $t$ of them to $I$. Each group is on our list. Thus we can try all possibilities for $I$ by taking unions of at most $k/t$ list entries. At the end, every remainder $S\setminus I$ has size less than $t$ and is itself on the list. Expanding $Q$ in parities on $T\setminus I$, we need only keep the terms indexed by these remainders. One of them must still have noticeable correlation with $f$. This yields a useful update: a listed parity times a restriction of $Q$ to the recovered variables, up to a sign. \Cref{sec:search} gives the details, including the nonadaptive parity search based on Feldman~\cite{Feldman07}.

This is where finding variables in groups pays off. Ignoring factors polylogarithmic in $n$, the list has size $2^{O(u)}$. Trying $k/t$ groups costs $2^{O(uk/t)}=2^{O(k\log(2k))}$, comparable to the cost of enumerating all descriptions of length $k$ on $k$ known variables. We can estimate the correlations of all the candidates on the same fresh sample, whose size depends only logarithmically on their number. This gives the following bounds per line (\cref{lem:local}):
\[
      \kappa=2^{O(u)}\poly(\log(2+n))\quad\text{queries},\qquad
      \poly(n)\,2^{O(k\log(2k))}\quad\text{time}.
\]
Although each update depends on the preceding ones, a query to the current residual requires just one value of $h$ and an evaluation of the current predictor. We can reserve the queries for all updates in advance.

\paragraph{Putting the parameters together.}
Recall that we need $D\ge64w/b$. With $D$ constant we would take $b$ of order $w$ and, even at constant accuracy, $u$ of order $\log w$. For $s=n$ the resulting grid size bound would be $n^{O(\log\log n)}$. The saving comes from letting $D$ grow: we can take $D$ to be a small constant times $\log w$ while keeping $2^{36D}=O(w^{1/8})$. For $s=n$ and $\eps=1/\log n$ this gives
\[
    w=\Theta(\log n),\qquad
    b=\Theta(w/\log w),\qquad u=\Theta(\log w).
\]
Thus $\kappa$ is polylogarithmic in $n$ and $\kappa^b$ is polynomial in $n$. Moreover $k\log(2k)=O(w^{1/8}\log^2 w)$, so the computation on each line also fits in polynomial time. For general $s$ and $\eps$, the cost per round is $\poly(n)2^{O(bu)}$, where
\[
    bu=O\!\left(\frac{w}{\log(2w)}
                    \left(\log(2w)+\log(1/\eps)\right)\right).
\]
Since $w=\Theta(U)$, this gives the dependence on $\eps$ in \cref{thm:dnf}.

\subsection{Beyond DNFs}

Consider again an OR of $m$ CNFs, this time with no assumption about the fraction of positive examples. Write $C_i$ for the indicator of the $i$th CNF and $Y$ for the sign of their OR. The same count that caused us difficulty in the agnostic setting turns out to be useful here. Put $P=2\sum_i C_i-1$. On every input we have $YP\ge1$. Hence for any $[-1,1]$-valued prediction $v$,
\[
    \err(\sgn v)\le\E_x |P(x)|\,|Y(x)-v(x)|=\ip{P}{Y-v}.
\]
Indeed, $Y-v$ has the sign of $Y$ wherever it is nonzero, and its magnitude is at least one on every mistake (we take $\sgn 0=1$). Thus we can afford to count a positive example once for each CNF it satisfies: each additional CNF only increases the weight of a nonnegative contribution. It suffices to reconstruct $Y$ once, preserving correlation with $P$. By linearity we can analyze each CNF separately, even though the learner only sees labels for the OR. We pay for the $m$ children in the accuracy we require on each line. For polynomial size and $\eps=1/n$ we can still take $b=\Theta(\log n/\log\log n)$, but now $u=\Theta(\log n)$. This gives the running time $n^{O(\log n/\log\log n)}$.

For larger depths we use switching lemmas~\cite{Hastad,Tal} to remove layers before applying the DNF argument. Recall that a decision tree of depth $w$ has a width-$w$ DNF obtained by listing accepting paths. It also has a width-$w$ CNF obtained by forbidding rejecting paths. Thus, if the bottom two layers of a circuit simplify to shallow decision trees under a restriction, we can choose the representation whose top gate merges with the parent gate, removing one layer. Each such step costs a factor of order $w$ in the number of blocks. These successive restrictions describe the distribution of a single random line; we still draw just one partition for each grid.

For agnostic learning we apply this argument to the entire depth-$d$ comparator, allowing a small probability that a restriction fails to simplify it. We take $w$ of order $U=\lceil\log(2s/\eps)\rceil$ and remove $d-2$ layers. This multiplies the DNF grid exponent by a factor of order $U^{d-2}$, as in \cref{thm:agnostic-ac}. For realizable learning we start with the children of the output gate, saving one layer. By expanding over the leaves of a common decision tree we get an exact sum of simpler functions, which lets us take $w$ of order $L=\lceil\log(2s)\rceil$ independently of the accuracy. This gives the second bound in the minimum in \cref{thm:main}. A simpler variant uses more blocks and matches correlations only with short parities, giving the first bound. \Cref{sec:reduction,sec:proofs} give the reductions and full parameter choices, and \cref{sec:parities} analyzes the variant using parities.

\subsection{Discussion}\label{sec:overview-discussion}

Perhaps the main question left open by our results is whether we can agnostically learn $n$-term DNFs in polynomial time at excess error $\eps=1/n$. Could we keep the Cartesian grid and shorten the lists by choosing the queries on each line \emph{adaptively}?

We can use $b=\Theta(\log n/\log\log n)$ blocks both at $\eps=1/\log n$ and at $\eps=1/n$. What changes is the accuracy we need on each line. At $\eps=1/n$, even matching the constant test requires estimating the mean to within an inverse-polynomial tolerance $\eta$. Divide a sufficiently large line into $\Theta(1/\eta)$ equal parts, each of measure at least $4\eta$. Until we query a given part, we cannot distinguish its indicator from the zero function, yet their means differ by more than $2\eta$. To succeed with probability $1-\eta$ on both inputs, even an adaptive procedure must query that part with probability at least $1-2\eta$ on the zero function. This already costs $\Omega(1/\eta)=n^{\Omega(1)}$ queries in expectation per large block, and the list sizes multiply.

Could we use fewer blocks? Doing so leaves more bits of each term free on average. In \cref{app:grid-size} we give a DNF whose terms use disjoint sets of $\Theta(\log n)$ variables. For small $b$, approximating its restriction by a sum of tests on polylogarithmically many bits forces the expected sum of absolute coefficients to be large. Since our bound on the loss per line includes $\eta\,\E\sum_i|c_i|$, we must then decrease $\eta$ even further. For this DNF, whatever the choice of $b$, bringing the correlation bound in \cref{prop:grid} down to $1/n$ requires $n^{\Omega(\log n/\log\log n)}$ distinct grid points with high probability. Increasing the description length $k$ is also costly: our search enumerates all $2^k$ assignments to $k$ bits. The argument leaves room for other adaptive query strategies or an analysis that exploits cancellation across lines.

Another question is whether we can obtain the same guarantees as our algorithm from \emph{independent} uniform examples. Each of our queries is uniform, but any grid in which two blocks vary contains a rectangle. Consider four distinct indices in a sample of $M$ independent uniform inputs. For the corresponding inputs to form a rectangle in the order
\[
       (r_1,c_1),\quad (r_1,c_2),\quad (r_2,c_1),\quad (r_2,c_2),
       \qquad r_1\ne r_2,\quad c_1\ne c_2 ,
\]
each coordinate must be constant along rows or along columns, giving $(a,a,a',a')$ or $(a,a',a,a')$. Only $4+4-2=6$ of the sixteen equally likely patterns qualify, since both forms include $0000$ and $1111$. Independence across coordinates and a union bound over ordered quadruples give
\[
    \Pr[\text{the sample contains a rectangle}]
       \le M^4(3/8)^n .
\]
This is exponentially small for $M=2^{o(n)}$ even if we choose the partition after seeing the sample.

We could form the missing corners by mixing blocks from different examples, but how would we label them? If we choose $y$ uniformly among all sign functions, its value at any unseen input is still a fair coin given the sample. It remains open whether we can efficiently preserve the correlations we need without filling in the missing labels.

It would also be interesting to see whether the learner in \cref{thm:dnf} can be made \emph{proper}. Our algorithm returns a circuit that thresholds a score computed from the stored grid. The best DNF enters only in the analysis: the corrections on different lines need not come from a common set of terms. Even if the circuit and the best DNF have the same error, they may make mistakes on disjoint sets of inputs. It is unclear how to achieve the same guarantee in comparable time while returning a DNF with at most $s$ terms.

Finally, we note that our results do not resolve Mansour's conjecture. Given the discrepancy between the runtime of our algorithm and what one would obtain from assuming Mansour's conjecture is true, it's unclear whether the techniques developed here can help with proving it.

\subsection*{Acknowledgements}
I'm grateful to Srinivasan Arunachalam and Arkopal Dutt for useful discussions and feedback that helped improve this manuscript.

%% file: sections/cartesian-grid.tex
\begin{figure}[!hb]
\centering
\definecolor{queryblue}{HTML}{1A5686}
\definecolor{roworange}{HTML}{B34B10}
\definecolor{targetgreen}{HTML}{005B50}
\begin{tikzpicture}[
    x=21pt, y=-17pt,
    every node/.style={inner sep=0pt, font=\small},
    query/.style={circle, fill=queryblue, minimum size=6pt},
    intermediate/.style={rectangle, fill=roworange, minimum size=6.5pt},
    result/.style={rectangle, rotate=45, fill=targetgreen, minimum size=7pt},
    predict/.style={line width=.9pt, -{Stealth[length=4pt,width=4pt]}},
    bit/.style={font=\footnotesize\ttfamily, text=black!80}
  ]
  \foreach \stage/\heading/\marker/\entry in {
      0/{\textbf{(a)} Query the grid}/query/{y(r_i,c_j)},
      1/{\textbf{(b)} Predict in each column}/intermediate/{G_1(\mathtt{11},c_j)},
      2/{\textbf{(c)} Predict in the new row}/result/{G_2(\mathtt{11},\mathtt{10})}} {
    \begin{scope}[xshift=\stage*148pt]
      \node at (1.18,-2.15) {\heading};
      \foreach \i/\bits in {0/00,1/01,2/10,3/11} {
        \node[bit] at (-.99,\i) {\bits};
        \node[bit] at (\i,-1.03) {\bits};
      }

      \ifcase\stage
        \fill[queryblue!7] (-.5,-.5) rectangle (3.5,2.5);
        \foreach \j in {0,3} {
          \fill[queryblue!7] (\j-.5,2.5) rectangle (\j+.5,3.5);
          \fill[queryblue!16] (\j-.5,-.5) rectangle (\j+.5,2.5);
        }
      \or
        \foreach \j in {0,3} {
          \fill[queryblue!10] (\j-.5,-.5) rectangle (\j+.5,2.5);
          \fill[roworange!14] (\j-.5,2.5) rectangle (\j+.5,3.5);
        }
      \or
        \fill[roworange!10] (-.5,2.5) rectangle (3.5,3.5);
        \fill[targetgreen!15] (1.5,2.5) rectangle (2.5,3.5);
      \fi
      \foreach \i in {-.5,.5,1.5,2.5,3.5} {
        \draw[black!32, line width=.35pt] (\i,-.5) -- (\i,3.5)
                                      (-.5,\i) -- (3.5,\i);
      }
      \ifnum\stage<2
        \foreach \j in {0,3} {
          \ifnum\stage=1
            \draw[predict, queryblue, shorten >=5pt] (\j,0) -- (\j,3);
          \fi
          \foreach \i in {0,1,2} \node[query] at (\j,\i) {};
        }
      \fi
      \ifnum\stage>0
        \foreach \j in {0,3} {
          \node[intermediate] at (\j,3) {};
          \ifnum\stage=2
            \draw[predict, roworange, shorten <=4pt, shorten >=6pt]
              (\j,3) -- (2,3);
          \fi
        }
      \fi
      \ifnum\stage=2 \node[result] at (2,3) {}; \fi

      \node (key) at (1.45,4.36) {$\entry\vphantom{y_j}$};
      \node[\marker] at ([xshift=-7.5pt]key.west) {};
    \end{scope}
  }
  \foreach \i in {0,1}
    \draw[predict, black!60, xshift=\i*148pt] (4.2,1.5) -- (5.12,1.5);
\end{tikzpicture}
\caption{Predicting at $(r,c)=(\mathtt{11},\mathtt{10})$ from a $3\times2$ grid. The six queried labels (circles) give two column predictions $G_1(\mathtt{11},\mathtt{00})$ and $G_1(\mathtt{11},\mathtt{11})$ (squares). These give the final prediction $G_2(\mathtt{11},\mathtt{10})$ (diamond).}
\label{fig:cartesian-grid}
\end{figure}
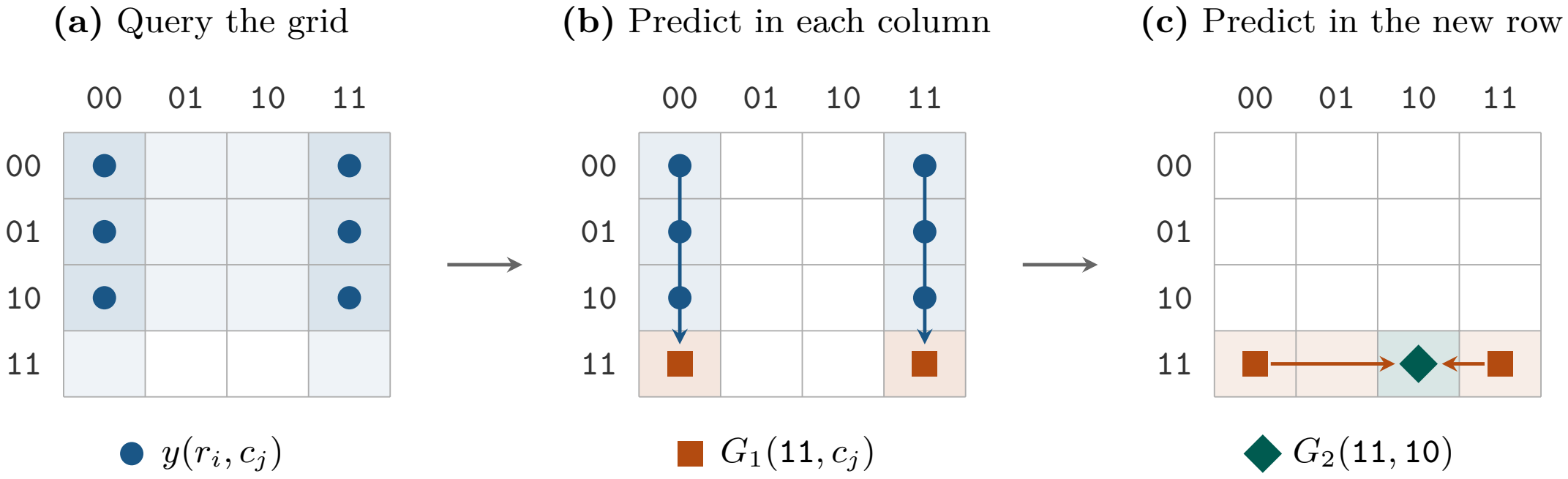

%% file: sections/preliminaries.tex
\section{Preliminaries}\label{sec:preliminaries}

We identify $\{0,1\}^n$ with $\F^n$, so addition of strings is bitwise XOR. Write $[n]=\{1,\ldots,n\}$. We use $\log$ for the base-two logarithm, $\ln$ for the natural logarithm and $\pi(t)=\powtwo{t}$ for the least power of two at least $t>0$.

\paragraph{Functions on the cube.}
All averages over the cube are uniform unless otherwise specified. For real functions on the same cube, write
\[
  \ip{f}{g}=\E_x f(x)g(x),\qquad
  \|f\|_p=(\E_x|f(x)|^p)^{1/p}\quad(1\le p<\infty),\qquad
  \|f\|_\infty=\max_x|f(x)|.
\]
We call $\ip{f}{g}$ the \emph{correlation} of $f$ and $g$, and say that $f$ is \emph{bounded} if $\|f\|_\infty\le1$. We use $\clip(t)=\max\{-1,\min\{t,1\}\}$ and take $\sgn(0)=1$. A Boolean formula with indicator $F$ has sign $2F-1$. In particular the positive literal $x_i$ has sign $2x_i-1$.

\paragraph{Labels and predictions.}
Let $Y\in\{-1,1\}$ be the label and write $y(x)=\E[Y\mid x]$. Each query at $x$ returns an independent draw from the conditional law of $Y$ given $x$. For deterministic labels this is always $y(x)$. For any sign hypothesis $H$,
\begin{equation}\label{eq:risk-correlation}
  \err(H)=\E_{x,Y}\frac{1-YH(x)}{2}=\frac{1-\ip{y}{H}}{2}.
\end{equation}
We can convert a bounded prediction $v$ to a sign hypothesis by drawing one threshold $\theta$ uniformly from $[-1,1]$ during training and setting $H_\theta(x)=\sgn(v(x)-\theta)$. Since $\Pr_\theta[H_\theta(x)=1]=(1+v(x))/2$, we have $\E_\theta H_\theta(x)=v(x)$ and hence $\E_\theta\err(H_\theta)=(1-\ip{y}{v})/2$.

\paragraph{Restrictions.}
A restriction $\sigma\in\{0,1,*\}^n$ fixes some coordinates and leaves the starred coordinates free. If $B$ is the set of free coordinates and $z$ is the assignment to the others, we write $f|_\sigma=f_{B,z}$. For any fixed $B$, averaging first over the free bits gives
\[
  \ip{f}{g}=\E_z\ip{f_{B,z}}{g_{B,z}}.
\]
In a random restriction with \emph{free probability} $p$, independently for each bit we leave it free with probability $p$ and otherwise fix it to a fair bit. Applying a second independent restriction with free probability $q$ to the remaining bits gives a restriction with free probability $pq$.

\paragraph{Fourier coefficients.}
For $S\subseteq[n]$, let $\chi_S(x)=(-1)^{\sum_{i\in S}x_i}$ and $\widehat f(S)=\ip{f}{\chi_S}$. Orthonormality gives $f=\sum_S\widehat f(S)\chi_S$ and $\|f\|_2^2=\sum_S\widehat f(S)^2$. Under a restriction, $\chi_S$ becomes $\chi_{S\cap B}$ multiplied by the sign $\chi_{S\setminus B}(z)$. Thus for $R\subseteq B$,
\begin{equation}\label{eq:restricted-fourier}
  \widehat{f_{B,z}}(R)=
    \sum_{S:\,S\cap B=R}\widehat f(S)\chi_{S\setminus B}(z),
  \qquad
  \E_z\widehat{f_{B,z}}(R)^2=
    \sum_{S:\,S\cap B=R}\widehat f(S)^2 .
\end{equation}
The cross terms vanish because distinct sets in the sum differ on at least one fixed coordinate.

\paragraph{Validation.}
For $J$ candidate hypotheses, let $\widehat{\err}(H_i)$ be the fraction of mistakes made by $H_i$ on a common independent sample of $N$ uniform inputs with fresh labels. Conditional on the candidates, Hoeffding's inequality and a union bound give
\begin{equation}\label{eq:validation}
  \Pr\!\left[\max_{i\in[J]}
    |\widehat{\err}(H_i)-\err(H_i)|>\xi\right]\le 2J e^{-2N\xi^2}.
\end{equation}
On the complementary event, minimizing empirical error gives risk at most $\min_i\err(H_i)+2\xi$.

%% file: sections/grid.tex
\section{Reconstruction on a Cartesian grid}\label{sec:grid}

We now prove the reconstruction guarantee used in the overview. It separates two tasks. The analysis of the unknown function $P$ will supply a representation on a random line. The algorithm will work with a known family of tests on a block and the values of the input function $g$. It must work for any fixed bounded $g$.

Assign each input bit an independent uniform color in $[b]$, where $b$ is a power of two, and denote the resulting blocks by $B_1,\ldots,B_b$. Empty blocks are allowed. A line in direction $j$ leaves $B_j$ free and fixes all other coordinates to a string $z$. Write $f_{j,z}$ for the restriction of any $f$ to the line, viewed as a function of the block string $x^{(j)}$. Over the partition and uniform $z$, each coordinate independently remains free with probability $1/b$ and otherwise receives a fair bit.

For each block fix a dictionary of bounded functions $Q$, called tests. A line procedure draws a tape $\omega$ specifying a list of at most $\kappa$ block assignments and a deterministic rule $\Line_\omega$. We write $v=\Line_\omega[h]$ for the bounded function it constructs using only the values of $h$ on the list. Thus $v$ can subsequently be evaluated at any block string.

\begin{proposition}[Grid reconstruction]\label{prop:grid}
Fix a real function $P$ with $\|P\|_\infty\le H_P$. For each direction $j$ suppose there is a representation
\begin{equation}\label{eq:representation}
  P_{j,z}=\sum_i c_i Q_i+e,\qquad
  \E\sum_i |c_i|\le A,\qquad \E\|e\|_1\le E .
\end{equation}
Here the $Q_i$ belong to the block dictionary. The coefficients, tests and remainder may depend on the line. The expectations include the partition, uniform fixing and any auxiliary randomness in the representation.

Let $0<\eta\le1$. Suppose that for every fixed block and fixed bounded input $h$, except with probability $\eta$ over the tape, the output $v=\Line_\omega[h]$ satisfies
\begin{equation}\label{eq:match}
            \sup_Q|\ip{h-v}{Q}|\le\eta .
\end{equation}
Then there is a bounded reconstruction $\mathcal H(g)$ of any fixed bounded $g$, using at most $\kappa^b$ nonadaptive values of $g$, satisfying
\begin{equation}\label{eq:grid}
     \E|\ip{P}{g-\mathcal H(g)}|\le b(\eta A+2E+2H_P\eta).
\end{equation}
If on the same success event we also have
\begin{equation}\label{eq:calibration}
       |\ip{h-v}{\psi(v)}|\le\eta
       \quad\text{for every nondecreasing }\psi:[-1,1]\to[-1,1],
\end{equation}
then the reconstruction also controls convex functions of its output. For every differentiable convex $\Phi$ with $|\Phi'|\le1$, write $\mathcal P(V)=\E_x\Phi(V(x))$. For every $a>0$,
\begin{equation}\label{eq:convex-grid}
    \E\left[\mathcal P(a\mathcal H(g))-\mathcal P(ag)\right]
       \le 3ab\eta .
\end{equation}
The algorithm uses neither $P$ nor the representation. One prediction requires at most $b\kappa^b$ line calculations and no further queries.
\end{proposition}

\begin{proof}
We first define a sequence of functions on the whole cube. Conditional on the partition draw independent tapes $\omega_1,\ldots,\omega_b$, one per block. Starting with $G_0=g$, define
\begin{equation}\label{eq:ideal}
       (G_j)_{j,z}=\Line_{\omega_j}[(G_{j-1})_{j,z}]
             \quad\text{for every }z,\qquad \mathcal H(g)=G_b .
\end{equation}
For a given $j$ the lines partition the cube, so this defines $G_j$ everywhere using only the first $j$ tapes. The following calculation shows how to evaluate the result without constructing any of these functions on the whole cube.

\paragraph{The data used by the learner.}
Let $A_j$ be the list specified by $\omega_j$, allowing repetitions. Store the tapes and the array $U_0$ of values of $g$ on $A_1\times\cdots\times A_b$. Given a test input $x$, compute, for $j=1,\ldots,b$ and each suffix of list entries $(t_{j+1},\ldots,t_b)$,
\begin{equation}\label{eq:eval}
   U_j(t_{j+1},\ldots,t_b)
   =\Line_{\omega_j}\big[U_{j-1}(\,\cdot\,,t_{j+1},\ldots,t_b)\big](x^{(j)}).
\end{equation}
The dot ranges over $A_j$. By induction this entry is exactly
\[
            G_j(x^{(1)},\ldots,x^{(j)},t_{j+1},\ldots,t_b).
\]
Indeed, the corresponding statement for $U_{j-1}$ supplies every value on the list required in \eqref{eq:ideal}, and the tape is the same. At $j=b$ the array consists of the single value $G_b(x)$. Stage $j$ uses at most $\kappa^{b-j}$ line calculations. If each list position is marginally uniform, independence across blocks makes each grid position uniform as well. Lists can be padded to a fixed length with unused uniform points.

\paragraph{Correlation error.}
For a fixed partition and tapes, averaging over a uniform test input first outside and then inside a block gives
\[
 \ip{P}{G_{j-1}-G_j}
      =\E_z\ip{P_{j,z}}{(G_{j-1})_{j,z}-(G_j)_{j,z}} .
\]
The average is over all fixings, including those that never occur in the stored array. This is why the definition on the whole cube in \eqref{eq:ideal} is useful. Condition on the partition, the previous tapes and an independently sampled uniform fixing $z$. The input $h=(G_{j-1})_{j,z}$ is now fixed independently of $\omega_j$. Put $v=(G_j)_{j,z}$. On success, \eqref{eq:representation} and \eqref{eq:match} give
\[
    |\ip{P_{j,z}}{h-v}|\le\eta\sum_i |c_i|+2\|e\|_1 .
\]
On failure use $|\ip{P_{j,z}}{h-v}|\le2H_P$. Averaging over the current tape and then over the conditioning bounds $\E|\ip{P}{G_{j-1}-G_j}|$ by $\eta A+2E+2H_P\eta$. Summing over $j$ proves \eqref{eq:grid}. This argument only requires a bound for one uniformly chosen line in each direction. In particular, we may reuse the tape on all parallel lines.

\paragraph{Potential increase.}
For \eqref{eq:convex-grid}, take $\psi(t)=\Phi'(at)$. This function is nondecreasing by convexity and bounded by assumption. The tangent inequality at $av$ and \eqref{eq:calibration} give, on success,
\[
      \E_{\mathrm{line}}[\Phi(av)-\Phi(ah)]
          \le a\ip{v-h}{\Phi'(av)}\le a\eta .
\]
On failure $|\Phi'|\le1$ gives an upper bound of $2a$. The expected increase is therefore at most $3a\eta$ per direction. Summing these increases proves \eqref{eq:convex-grid}.
\end{proof}

%% file: sections/margin.tex
\section{From correlation to prediction}\label{sec:prediction}

We apply \cref{prop:grid} in two ways. In the realizable case we use \eqref{eq:grid} once with $g=Y$. In the agnostic case we apply it to a sequence of scores, using \eqref{eq:convex-grid} to control their growth. In both cases we first bound the expected error of one run, called a trial. We then use an independent sample of labeled examples to estimate the error of each of several trials and select a predictor. We call this last step validation.

\subsection{One reconstruction for a realizable threshold}\label{sec:margin}
A threshold of Boolean indicators $C_1,\ldots,C_m$ is the sign of a weighted sum of them plus a constant. Suppose the target sign $Y$ is such a threshold, with real coefficients scaled so that the sum has margin at least one. Let $W$ bound the total absolute weight after scaling, including the constant. In symbols,
\begin{equation}\label{eq:margin}
   P=a_0+\sum_{i=1}^m a_i C_i,\qquad
   Y(x)P(x)\ge1\ \text{for all }x,\qquad
   \sum_{i=0}^m|a_i|\le W ,
\end{equation}
In particular $\|P\|_\infty\le W$. For a bounded $v$, the sign of $Y-v$ wherever nonzero is $Y$. At a mistake of $\sgn v$, $|Y-v|\ge1$, and the margin gives $|P|\ge1$. Consequently
\begin{equation}\label{eq:identity}
     \err(\sgn v)\le\E_x |P(x)|\,|Y(x)-v(x)|=\ip{P}{Y-v}.
\end{equation}
Taking $g=Y$ in \cref{prop:grid} gives the following.

\begin{corollary}\label{cor:margin}
If the right side of \eqref{eq:grid} is at most $\eps/16$ for $P$ in \eqref{eq:margin}, then $\sgn\mathcal H(Y)$ has expected error at most $\eps/16$. Repetition and validation give error at most $\eps$ with probability at least $1-\delta$.
\end{corollary}
\begin{proof}
The expectation bound is \eqref{eq:identity}. By Markov's inequality a trial has error at most $\eps/4$ with probability at least $3/4$. Run $J=\lceil\log(2/\delta)\rceil$ independent trials. On a common independent validation set of $O(\eps^{-2}\log(2J/\delta))$ uniform labeled examples choose the trial with least empirical error. With probability at least $1-\delta$ some trial has error at most $\eps/4$ and every validation error is accurate to $\eps/4$, by Hoeffding's inequality and a union bound. All validation queries can be chosen in advance.
\end{proof}

\paragraph{Applying the threshold argument to a circuit.}
For an OR of indicators $C_i$ use $P=2\sum_i C_i-1$; for their AND use $P=1-2\sum_i(1-C_i)$. The latter counts failed children in place of accepting ones. Complementing a child by exchanging AND with OR and negating its literals preserves both depth and size. Remove repeated inputs to the top gate and group its direct literal inputs into one additional gate of the same type. Thus for a depth-$d$ circuit of size $s$ we may use $m\le s+1$, $W=2s+3$ and child depth $h=d-1$. Constants and literal targets also admit these bounds. The learner need not know the type of the top gate or any of its coefficients. This is why we can prove the circuit result by analyzing a more general learner for thresholds with weight bound $W$.

%% file: sections/potential.tex
\subsection{Repeated reconstruction for agnostic prediction}\label{sec:potential}

For arbitrary labels the product $C(x)(y(x)-v(x))$ may be negative, so the argument in \eqref{eq:identity} no longer works. We will compare a sequence of our predictions to one fixed sign $C$. At a point with accumulated score $v$, a real prediction $z$ earns $vz$ in cumulative correlation if the score is the sum of the labels. To make the prediction change gradually, subtract a quadratic penalty $\lambda z^2/2$ before maximizing over $z$. This is the quadratic regularization used in online learning~\cite{Online}. Here the accumulated score is reconstructed after each addition, so we must also account for each reconstruction.

Fix an excess error allowance $0<\alpha\le1/2$. Let $\lambda$ be the least power of two at least $8/\alpha$, set $T=\lambda^2$, and define
\[
 \Phi(v)=\max_{|z|\le1}\{vz-\lambda z^2/2\},\qquad
 q(v)=\Phi'(v)=\clip(v/\lambda),\qquad
 \mathcal P(V)=\E_x\Phi(V(x)).
\]
The maximizer is the unconstrained optimum $v/\lambda$ clipped to $[-1,1]$. Substitution gives $\Phi(v)=v^2/(2\lambda)$ for $|v|\le\lambda$ and $\Phi(v)=|v|-\lambda/2$ otherwise. Thus $\Phi$ is the integral of $q$ used in the overview. Its derivative is $1/\lambda$-Lipschitz, and $\Phi(0)=0$. For $|c|\le1$ we have
\begin{align}
     \Phi(v)&\ge cv-\lambda/2,\label{eq:lower}\\
     \Phi(v+h)&\le\Phi(v)+q(v)h+h^2/(2\lambda).\label{eq:upper}
\end{align}
The first inequality evaluates the maximum at $z=c$ and uses $c^2\le1$. The second integrates the bound $|q(v+t)-q(v)|\le |t|/\lambda$. Below we use the first to compare the final score to $C$, and the second to charge each addition to the prediction made just before it.

\begin{proposition}[Reconstruction criterion]\label{prop:criterion}
Fix a sign comparator $C$. Suppose for each $1\le a\le T$ there is a randomized reconstruction $\mathcal H_a$ from nonadaptive values of any fixed $g:\F^n\to[-1,1]$ to a bounded function, with
\begin{align}
   \E|\ip{g-\mathcal H_a(g)}{C}|&\le \rho,\label{eq:corr}\\
   \E\big[\mathcal P(a\mathcal H_a(g))-\mathcal P(ag)\big]
       &\le a\rho,\qquad \rho\le1/(2\lambda^3).\label{eq:pot}
\end{align}
The algorithm need not know $C$. With fresh tapes at each call, these reconstructions yield a sign predictor with expected risk at most $\err(C)+\alpha/4$. The expectation includes the choice of the predictor during training.
\end{proposition}
\begin{proof}
We first replace label queries by values of a single bounded function $f$ within each trial. For stochastic labels, consider a random table $f$ containing at each input the average of $\lambda^2$ independent oracle answers. It is independent of every reconstruction tape. We need only the entries at the preselected locations. We may query $\lambda^2$ times at every list position and keep the first average for each distinct point, using it at all occurrences in the trial. Conditional on any choice of lists this has the law of reading the independent table there. By the variance bound, $\E\|f-y\|_1\le 1/\lambda$. For deterministic labels take $f=y$.

\paragraph{The score update.}
Condition on $f$. Start at $V_0=0$ and for $a=1,\ldots,T$ set
\begin{equation}\label{eq:round}
          g_a=(V_{a-1}+f)/a,\qquad V_a=a\mathcal H_a(g_a).
\end{equation}
Inductively $\|V_a\|_\infty\le a$ and $\|g_a\|_\infty\le1$. Each new tape is independent of its input given the past. The change $V_a-V_{a-1}$ is $f$ plus the error $a(\mathcal H_a(g_a)-g_a)$. Thus the expected correlation lost in this step is at most $a\rho$ by \eqref{eq:corr}. Summing,
\[
       \E\ip{V_T}{C}\ge T\ip{f}{C}-\rho\sum_{a=1}^T a .
\]
On the other hand, applying \eqref{eq:pot} followed by \eqref{eq:upper} to the step from $V_{a-1}$ to $V_{a-1}+f$ gives
\[
       \E\mathcal P(V_T)
        \le\sum_{a=1}^T\E\ip{q(V_{a-1})}{f}
                  +T/(2\lambda)+\rho\sum_{a=1}^T a .
\]
The lower bound \eqref{eq:lower} with $c=C(x)$ now yields
\begin{align*}
  T^{-1}\sum_{a=1}^T \E\ip{q(V_{a-1})}{f}
    &\ge \ip{f}{C}-\lambda/(2T)-1/(2\lambda)-(T+1)\rho\\
    &\ge \ip{f}{C}-2/\lambda .
\end{align*}
\paragraph{Producing a deterministic sign.}
Choose the index $a$ uniformly at training time. Suppose the values of $q(V_{a-1})$ are dyadic, meaning integer multiples of $2^{-m}$ for a known nonnegative integer $m$. Take a uniform $J\in\{1,\ldots,2^{m+1}\}$, once for the whole predictor, and output $+1$ at $x$ exactly when $J\le 2^m(1+q(V_{a-1}(x)))$. Its conditional mean is $q(V_{a-1}(x))$. The reconstructions below have this precision with $m$ known in advance. For general real scores one may equivalently use a uniform threshold on $[-1,1]$ in the mathematical criterion. Replacing $f$ by $y$ in both correlations costs at most $2\E\|f-y\|_1$. Thus by \eqref{eq:risk-correlation} the expected risk is at most $\err(C)+2/\lambda\le\err(C)+\alpha/4$.
\end{proof}

\paragraph{Validation.}
It is possible to beat the comparator. In particular excess risk can have either sign. For a trial with risk $R$, use nonnegativity of $R$ itself:
\[
  \Pr[R\le\err(C)+\alpha/2]
    \ge 1-\frac{\err(C)+\alpha/4}{\err(C)+\alpha/2}
    \ge \alpha/5 .
\]
Use $J_0=\lceil(5/\alpha)\ln(2/\delta)\rceil$ independent trials, including fresh tables, and choose the one of least empirical risk on a common independent validation set of $N=\lceil(8/\alpha^2)\ln(4J_0/\delta)\rceil$ uniform labeled examples. By independence, the probability that no trial has risk at most $\err(C)+\alpha/2$ is at most $\delta/2$. By \eqref{eq:validation}, all empirical risks are accurate to $\alpha/4$ except with probability at most $\delta/2$. Thus with probability at least $1-\delta$ the selected risk is at most $\err(C)+\alpha$. Choose the validation points in advance and use fresh labels even at coincident locations. This step requires the guarantee for only one fixed comparator.

\paragraph{Implementation with grids.}
Use \cref{prop:grid} with $P=C$ and $H_P=1$. The two expectations in \eqref{eq:corr} and \eqref{eq:pot} are bounded by $\rho$ and $a\rho$, respectively, with
\begin{equation}\label{eq:rho}
        \rho=b(\eta A+2E+3\eta).
\end{equation}
With at most $\kappa$ values per line this requires at most $T\lambda^2\kappa^b$ label queries per trial before validation. During training compute and store $g_a$ on the new grid in \eqref{eq:round}, using one evaluation of the stored $V_{a-1}$ and one entry of $f$ per point. Each $V_a$ now has its own input array for \eqref{eq:eval}. Evaluating it never calls $V_{a-1}$ again. If a line calculation costs $M_{\mathrm{line}}$, building all arrays for a trial after collecting the labels takes at most $O(Tb\kappa^{2b}M_{\mathrm{line}})$ work up to polynomial overhead for indices, tapes and arithmetic. A prediction uses one stored array, or the zero initial score. All tapes for all rounds can be drawn at the start. Although the functions being reconstructed depend on earlier rounds, the query points do not.

%% file: sections/reverse.tex
\section{Representing a CNF on a random line}\label{sec:reverse}

We now supply the tests needed in \eqref{eq:representation}. Consider a single width-$w$ CNF. We need bounds for the sum of absolute coefficients and for the approximation error on a random line. Neither bound should depend on the number of clauses. We obtain them in two steps. First we reduce width exactly in a signed sum, paying for the number of summands in expectation. Then we approximate each summand by disjoint tests whose descriptions can be enumerated. Both steps are statements about the unknown formula; the learner only needs the resulting bounds and the definition of the tests.

\subsection{A reverse signed expansion}

Remove clauses that are always true and delete repeated literals. Fix an order of the $m$ remaining clauses before drawing a restriction. Write the CNF indicator as $C=\prod_{i=1}^m(1-T_i)$, where $T_i$ is the term specifying the unique assignment on the variables of clause $i$ that falsifies it. A term is \emph{forced true} under a restriction if it holds for every assignment of the free bits.

For a wide surviving clause we use the identity $(1-T_i)G=G-T_i(G|_{T_i=1})$, where $G$ is the product of the other factors and $G|_{T_i=1}$ substitutes the values specified by $T_i$. This gives two branches, skipping the clause or fixing its remaining variables. In the latter branch we retain the factor $T_i$ as a conjunction of unit clauses. Counting the number of variables fixed by these corrections will control the number of summands.

\begin{lemma}[Reverse expansion]\label{lem:reverse}
Let $C$ have width at most $w$, and let $\rho$ independently leave each bit free with probability $0<p\le1/2$ and otherwise fix it fairly. For any integer $D\ge2$ there is an exact identity
\[
          C|_\rho=\sum_{\nu}\sigma_\nu C_{\rho,\nu},
             \qquad \sigma_\nu\in\{-1,1\},
\]
in which each summand is a CNF indicator of width at most $D-1$. Let $N_v(\rho)$ count summands in which the expansion fixed $v$ additional variables, counting multiplicity. Then
\[
       N_0(\rho)\le1,\qquad
       \E_\rho N_v(\rho)\le(8epw/D)^v\quad(v\ge1).
\]
In particular if $D\ge 64pw$, the expected total number of summands is at most two.
\end{lemma}

\begin{proof}
Maintain a partial assignment extending $\rho$ and a conjunction of unit clauses enforcing its additional assignments, called the mask. Also maintain a sign and a product of short clauses. Initially the mask, sign and product equal one. Process $i=m,m-1,\ldots,1$, separately on each branch, using the current restriction of $T_i$.
\begin{itemize}
\item If $T_i$ is identically zero, do nothing. If it is identically one, terminate this branch with zero contribution.
\item If $T_i$ has between one and $D-1$ free variables, put its complement into the product of short clauses.
\item Otherwise expand the factor as $1-T_i$. The first child skips the term. The second flips the sign, fixes every remaining variable of the term to make it true, and adds those values to the mask.
\end{itemize}
A later fixing can also be substituted into all stored short clauses since the mask enforces it. Distributivity proves the identity. Count completed branches even if their stored short clauses are jointly inconsistent. It is essential to terminate a branch when the term currently being processed is forced true.

\paragraph{Encoding a completed branch.}
Write $i_1<\cdots<i_q$ for the indices at which the second child was taken, in \emph{increasing} order. Let $A_j$ be precisely the variables newly fixed when processing $i_j$. These sets are disjoint, $d_j=|A_j|\ge D$, and $\sum_j d_j=v$. The code consists of the final restriction $\beta$, the composition $(d_1,\ldots,d_q)$, and the positions of $A_j$ in the original clause $i_j$ for each $j$. The indices $i_j$ themselves are not recorded.

Start the decoder at $\beta$. The first forced true term, in increasing index order, is $T_{i_1}$: it was deliberately made true and every smaller index was processed with precisely this restriction, without terminating the branch. Read the indicated positions of $A_1$ and restore them to stars. More generally, just before decoding $i_j$ the restriction consists of $\rho$ with exactly $A_j,\ldots,A_q$ filled. This is the restriction immediately after the branch chose $i_j$ in the expansion. Thus $T_{i_j}$ is forced true. Between $i_j$ and the preceding chosen index there was no other fixing, so no intervening term was forced true. Earlier chosen terms have had their newly fixed variables restored to stars; earlier unchosen terms were processed under extensions of the current restriction, and could not have been forced true here either. This proves the decoder's rule by induction. Restoring $A_j$ does not erase a bit needed by a larger chosen index, even when many clauses share variables. At the end the decoder knows $\rho$ and every branch choice.

\paragraph{Counting.}
The ratio of the probability of $\rho$ to that of $\beta$ is $(2p/(1-p))^v$. For a fixed composition the position lists have at most $\prod_j\binom{w}{d_j}\le(ew/D)^v$ possibilities. For any such data, sum the probabilities of the possible final restrictions, using injectivity. There are at most $2^{v-1}$ compositions of $v\ge1$, so
\[
       \E_\rho N_v(\rho)
       \le 2^{v-1}(ew/D)^v(2p/(1-p))^v
       \le (8epw/D)^v .
\]
There is at most one branch with no fixings. The asserted expectation follows by summing the geometric series.
\end{proof}

The saving comes from recovering each term index from the restriction itself. Recording the index would have introduced a factor of $m$ for each correction. The width conclusion applies to the summands; a difference of narrow CNFs can still have large CNF width.

%% file: sections/descriptions.tex
\subsection{Describing narrow CNFs by conditioning}\label{sec:descriptions}

The preceding lemma bounds the width of each CNF in the sum. It leaves open how many variables are needed to describe it. We will represent most of its satisfying set as a disjoint union of regions, each described on few variables. We allow a description to specify many constraints implicitly, since the grid can afford extra computation to evaluate a test.

A \emph{pattern} is a conjunction specifying one assignment on a subset of the coordinates. Its width is the size of the subset. The empty pattern is always true. Write $\mu$ for uniform probability. In an ordered list of patterns, call the first satisfied pattern the \emph{first hit}. We will subdivide a region according to its first hit in a list determined by the region itself. To see why this can give few regions, we first bound how many different first hits can have appreciable probability in any one list. We use the argument of Lovett, Wu, and Zhang~\cite{LWZ} in the form given by Gajulapalli and Saraogi~\cite[Lemma~2.6]{GS}.

\begin{lemma}[First satisfied pattern]\label{lem:firsthit}
In an ordered list of patterns of width at most $t$, let $a_i$ be the probability that pattern $i$ is the first one satisfied. For $0<\beta<1$,
\[
                    \sum_i a_i^\beta\le (2/\beta)^t .
\]
\end{lemma}
\begin{proof}
Fix each coordinate independently with probability $\beta$, giving it a fair value, and leave the rest free. For an event of measure $a$, the probability that the restriction has a completion in the event is at least $a^\beta$. Indeed, induct on the dimension. For the two slices of the event at the last bit write $a_0,a_1$ for their measures, $m=\max a_i$, and assume $m>0$. When the bit is free we can use the larger slice. Thus a lower bound is
\[
 (1-\beta)m^\beta+\beta(a_0^\beta+a_1^\beta)/2
 \ \ge\ m^\beta(1-\beta+\beta a/m)\ \ge\ a^\beta ,
\]
using $z^\beta\ge z$ on $[0,1]$ and the tangent at one.

Call an index useful if some completion has it as first hit. To encode a restriction and a useful index, fill all the free positions of its pattern to satisfy it and record their positions within the pattern. The index can be recovered as the first forced hit: the witnessing completion still extends the new restriction. The recorded positions then recover the original stars. For a fixed set of $r$ positions the probability ratio is $(2(1-\beta)/\beta)^r$. Summing over sets of positions bounds the expected number of useful indices by $(1+2(1-\beta)/\beta)^t$. The projection bound applied to each first-hit event proves the claim.
\end{proof}

\paragraph{What a description specifies.}
The next definition gives the dictionary for the line procedure. The basic operation is to exclude a pattern by writing down its literals. We also allow a single instruction to exclude many rare patterns on the variables already named, by computing their probabilities from the preceding instructions. This uses the idea from Gajulapalli and Saraogi~\cite[Lemma~2.8]{GS} of identifying a possible error by a short list. We repeat the construction inside each first-hit region.

Start with the region $F$ equal to the whole cube and an empty ordered set $J$ of variables. A description consists of instructions of the following three kinds, for a fixed integer $D\ge1$.
\begin{enumerate}[label=\arabic*.]
\item Exclude a nonempty pattern $T$ of width at most $D$, replacing $F$ by $F\cap\{\neg T\}$. Append any new coordinates to $J$ in their order of first appearance.
\item Form the list $\mathcal L(F,J)$ of all nonempty patterns $H$ of width at most $D$ on $J$ satisfying
      \[
                          \mu(H\mid F)< 2^{-32D}.
      \]
      Use a fixed order on the patterns in the local numbering of $J$. Intersect $F$ with the event that a specified $H$ is the first satisfied pattern in this list.
\item Intersect $F$ with the event of no hit in the same list and end.
\end{enumerate}
The test is the indicator of the final region. If $F$ becomes empty, or the description is invalid, use the zero test. The length counts all the literal occurrences written in instructions 1 and 2. Each such instruction costs at least one. Instruction 3 is used just once, at the end. The constants are also allowed. Every region is a width-$D$ CNF: a first hit requires avoiding a prefix and enforcing the indicated pattern by units. The expanded CNF can have many more clauses than the length of the description.

On at most $k$ abstract variables there are $2^{O(k\log(2k))}$ descriptions of length at most $k$ for fixed $D\le k$. They can all be enumerated and evaluated within this time. In fact there are at most $3^k$ patterns to check per instruction and at most $2^k$ assignments for exact counts. One can store the current region as a table while decoding a description. A subsequent restriction of the \emph{resulting test} can be evaluated by substituting values in this table; the conditional probabilities are always computed before this substitution.

\begin{lemma}[Disjoint descriptions]\label{lem:describe}
Let $D\ge1$, $u\ge16D$ be integers, and $K(D)=2^{36D}$. Any width-$D$ CNF indicator $C$, with arbitrarily many clauses and variables, has an underapproximation
\[
       C'=\sum_{\ell=1}^m Q_\ell\le C,\quad
       \E(C-C')\le2^{-u},\quad m\le2^u ,
\]
where the tests have disjoint supports and each has a description of length at most $K(D)u$. In particular each uses at most $K(D)u$ variables.
\end{lemma}
\begin{proof}
Constants are immediate. Write the forbidden patterns of $C$ in a fixed order. At every node use the region $F$ and variable set $J$ described by the instructions so far. Drop a region as soon as its measure is below $2^{-2u}$. This includes the region just after the last instruction of a description.

While some original forbidden pattern $T$ has $\mu(T\mid F)\ge\tau:=2^{-33D}$, exclude the first such $T$ by instruction 1. These exclusions never remove a point of $C$. When the loop ends without dropping the region, form $\mathcal L(F,J)$. For any original forbidden pattern $T$, let $H$ consist of its literals in $J$. Since $F$ depends only on $J$,
\[
            \mu(H\mid F)
             =2^{|T|-|H|}\mu(T\mid F)<2^D\tau=2^{-32D}.
\]
In particular $H$ is nonempty and belongs to the list. Thus every point in the no-hit region satisfies $C$: violating even one clause would satisfy its corresponding $H$. The converse can fail, since the list may include patterns unrelated to any clause. This is why we continue the search on the first-hit regions. End the no-hit branch by instruction 3 and output its indicator unless dropped. Recurse on each first-hit region, entering it by instruction 2. These regions and the no-hit region partition $F$. This recursion is only an existence proof; the learning algorithm knows no original forbidden patterns.

\paragraph{Length and termination.}
Each exclusion multiplies the region's measure by at most $1-\tau$, and each first-hit instruction by at most $2^{-32D}$. Hence the numbers of exclusions and first-hit instructions on any path, including its last step if dropped, are at most $1+2u/\tau$ and $1+u/(16D)$, respectively. This proves termination and the claimed length bound since each costs at most $D$ literals.

\paragraph{Counting all paths together.}
The lists at different nodes can depend on all preceding choices. To use \cref{lem:firsthit} just once we encode all terminal regions by a single ordered list. Associate to every terminal region, including every dropped one, the conjunction of the patterns specified in its first-hit instructions. Discard empty regions and remove repeated literals. The resulting pattern has width at most $D+u/16\le u/8$. Order these patterns by a depth-first traversal of the tree, visiting first-hit children in list order and the no-hit child last. Every input in a terminal region satisfies its associated pattern and fails every earlier one. Indeed, at the first divergence from an earlier path the earlier path takes a first hit that this input avoids. There is no divergence at the deterministic exclusions. This proves the assertion even though the lists below a node depend on its branch and need not agree with one another.

If $p_\ell$ is the measure of a terminal region, then it is at most its corresponding first-hit probability in this single list. \Cref{lem:firsthit} at $\beta=1/4$ gives
\[
               \sum_\ell p_\ell^{1/4}\le 8^{u/8}=2^{3u/8}.
\]
At most $2^{u/2}2^{3u/8}\le2^u$ regions have measure at least $2^{-2u}$. The smaller ones have total measure at most $2^{-3u/2}2^{3u/8}\le2^{-u}$. The only possible loss on $C$ comes from these dropped regions, proving the lemma.
\end{proof}

The length bound concerns the instructions. Replacing every implicit test by its fully expanded CNF can increase this length. \Cref{sec:sparse} gives an alternative argument with an explicit clause bound of $2^{O(D\log(2D))}u$ literal occurrences when $u\ge1024D^2$.

%% file: sections/implementation.tex
\section{Matching correlations on unknown variables}\label{sec:search}

Our line procedure must match correlations with the tests of \cref{sec:descriptions} without trying every way to assign their variables to input coordinates. We first solve this search problem for the simpler test $\chi_S$. We will then fix most coordinates at random so that a parity on a large unknown set becomes a parity on a small set that we can find.

\subsection{Finding short parities}\label{sec:fast}

In this subsection $k$ is the dimension of the cube and $L$ is a limit on parity size. Write $\mathcal D_L(k)=\{S\subseteq[k]:|S|\le L\}$. For a function $v$, call a frequency $S$ \emph{heavy} at threshold $\theta>0$ if $|\widehat v(S)|=|\ip{v}{\chi_S}|\ge\theta$. There are at most $1/\theta^2$ heavy frequencies for bounded $v$, by Parseval. We want to list all the short heavy ones; extra entries are harmless because we can estimate their correlations on a fresh sample. We use the nonadaptive parity search of Feldman~\cite{Feldman07}, keeping the number of queries polylogarithmic in the dimension.

\begin{lemma}[Finding a short parity]\label{lem:bucket}
Given nonadaptive value access to a fixed $v:\F^k\to[-1,1]$, $L\ge1$ and $0<\theta,\xi\le1/2$, one can return a list containing all $S\in\mathcal D_L(k)$ with $|\widehat v(S)|\ge\theta$ with probability at least $1-\xi$. The list size and query count are polynomial in $L,\theta^{-1},\log(2+k),\log(2/\xi)$. Each query is marginally uniform and the time is polynomial in these parameters, $k$ and the bit precision.
\end{lemma}
\begin{proof}
We use two facts. First, shifting the input by a string $t$ multiplies the contribution of frequency $S$ by $\chi_S(t)$, since $\chi_S(x+t)=\chi_S(x)\chi_S(t)$. A short list of such signs suffices to recover a small set $S$. Second, we can estimate these signs by randomly grouping frequencies and computing the sum of their contributions in each group.

\paragraph{Which shifts identify a set?}
Identify $S$ with its binary incidence vector. Construct a random collection of shifts $\mathcal V$ as follows. Allocate the $k$ indices independently to $q$ bins, for $q$ the next power of two at least $8L^2$. Include the zero vector, the indicator of each bin and, for each bin and each bit of a binary index, the indicator of those indices in the bin whose corresponding bit is one. Use $\lceil\log(2+k)\rceil$ bits. Write $M$ for the length of this list, counting repetitions. For fixed $S$ of size at most $L$, with probability at least $15/16$ no two of its indices collide. In this case $\{\chi_S(t):t\in\mathcal V\}$, with the shifts indexed, recovers $S$: odd bins each contain one member of $S$ and the other tests give its binary index.

\paragraph{How to read the signs from values of the function.}
Independently take $a$ uniform in $\F^k$ and $R$ uniform in $\F^{k\times l}$, where $2^l$ is the next power of two at least $64M/\theta^2$. Query $v(a+t+Rz)$ for all shifts $t$ and $z\in\F^l$. Call the group of frequencies $U$ with $R^\top U=\alpha$ the bucket indexed by $\alpha\in\F^l$. For each bucket compute
\[
    D_{\alpha,t}
      =2^{-l}\sum_z v(a+t+Rz)(-1)^{\alpha\cdot z}
      =\sum_{R^\top U=\alpha}\widehat v(U)\chi_U(a+t).
\]
The equality follows by expanding $v$ and averaging over $z$: the sign $(-1)^{(R^\top U+\alpha)\cdot z}$ has mean zero unless $R^\top U=\alpha$. In bucket $\alpha=R^\top S$ the mean square difference from $\widehat v(S)\chi_S(a+t)$, over $a,R$ for fixed shifts, is
\[
    2^{-l}\sum_{U\ne S}\widehat v(U)^2\le2^{-l}.
\]
Indeed $a$ cancels the cross terms and $R^\top(U+S)=0$ with probability $2^{-l}$ for each $U\ne S$. With probability at least $15/16$ all $M$ differences have magnitude below $\theta/2$, by Markov's inequality and a union bound. For a heavy $S$ the sign of $D_{\alpha,t}D_{\alpha,0}$ then gives $\chi_S(t)$.

Attempt the decoding in every bucket; keep only valid sets of size at most $L$. Repeat independently $O(\log(2/(\theta\xi)))$ times. Since at most $\theta^{-2}$ coefficients are heavy by Parseval, the union of lists works with the stated probability. An invalid decoding may simply be skipped. Uniformity of each query follows from the shift $a$. This proof also works when $R$ has a kernel.
\end{proof}

\begin{corollary}[Agnostic learning of parities]\label{cor:agnostic-parities}
For $1\le r\le n$, let $\mathcal C_r=\{\chi_S:S\in\mathcal D_r(n)\}$. With probability at least $1-\delta$ one can return $H\in\mathcal C_r$ with $\err(H)\le\opt_{\mathcal C_r}+\eps$ using $\poly(r,1/\eps,\log(2+n),\log(1/\delta))$ nonadaptive, marginally uniform membership queries. The running time is $\poly(n,1/\eps,\log(1/\delta))$. Taking $r=n$ gives a proper learner for all parities. The same holds if both signs of each parity are allowed.
\end{corollary}
\begin{proof}
Run the search of \cref{lem:bucket} with $k=n$, $L=r$, $\theta=\eps/2$ and $\xi=\delta/2$, using a fresh label in each summand of $D_{\alpha,t}$. Conditional on $a,R$ and the shifts, the resulting estimate has mean $D_{\alpha,t}$ for $v=y$. Its expected conditional variance is
\[
   2^{-2l}\sum_z \E_{a,R}\big[1-y(a+t+Rz)^2\big]
      =2^{-l}(1-\|y\|_2^2).
\]
The mean squared error for exact values of $y$ is at most $2^{-l}\|y\|_2^2$ by Parseval, so the bound $2^{-l}$ still holds. Thus with probability at least $1-\delta/2$ the list contains every $S\in\mathcal D_r(n)$ with $|\widehat y(S)|\ge\eps/2$.

Keep the allowed signs of each listed parity and add one parity on an unlisted support in $\mathcal D_r(n)$ if one exists. Given the list size bound $B$, it suffices to check the first $B+1$ supports in order of size, or all supports if fewer. On success, every parity on an unlisted support has risk within $\eps/4$ of $1/2$, since $\err(\sigma\chi_S)=(1-\sigma\widehat y(S))/2$. Thus even if an optimal support is missing, the best candidate has risk at most $\opt_{\mathcal C_r}+\eps/2$.

Reserve $O(\eps^{-2}\log((B+1)/\delta))$ independent uniform queries in advance and return the candidate of least empirical error on them. By Hoeffding's inequality and a union bound, all candidate errors are accurate to $\eps/4$ except with probability $\delta/2$. Selection therefore costs at most another $\eps/2$ in risk.
\end{proof}

%% file: sections/local.tex
\subsection{Matching short descriptions with few queries}\label{sec:local}

We now construct $\Line_\omega[h]$ from \cref{prop:grid}. Here $n$ denotes the number of bits on the line, $k$ bounds the length of a description, and $\ell$ sets the tolerance $\eta=2^{-\ell}$. In addition to the tests of \cref{sec:descriptions}, we allow ordinary CNFs, counting their literal occurrences. The two conclusions below correspond to matching the dictionary and controlling the potential, respectively. By \eqref{eq:eval}, only the number of queried values of $h$ is raised to the power $b$ in the cost of a grid.

\begin{lemma}[Short descriptions on unknown variables]\label{lem:local}
Let $16\le\ell\le k\le 2^{\ell-1}$ be integers and let $h:\F^n\to[-1,1]$ be fixed. A random tape specifies a list of $2^{O(\ell)}\poly(\log(2+n))$ marginally uniform points. From the tape and $h$ on the list one can compute a bounded $v$ such that, except with probability $2^{-\ell}$,
\begin{align}
    |\ip{h-v}{Q}|&\le 2^{-\ell}
         &&\text{for every test $Q$ of length at most $k$,}\label{eq:tests}\\
    |\ip{h-v}{\psi(v)}|&\le 2^{-\ell}
         &&\text{for every nondecreasing $\psi:[-1,1]\to[-1,1]$.}
         \label{eq:self}
\end{align}
Here the descriptions may use any $1\le D\le k$. Construction and evaluation each take time $\poly(n)\,2^{O(k\log(2k))}$, with an additional polynomial factor in the bit length of the input values. The output values are dyadic with $O(\ell)$ fractional bits, including on failure.
\end{lemma}

\begin{proof}
Start with $v=0$. At each stage search for a bounded function correlated with the residual $f=(h-v)/2$. The division by two ensures $|f|\le1$. Fix the parameters
\[
   \tau=2^{-\ell-1},\qquad \gamma=\tau\,2^{-\ell-1},\qquad
   t=\lfloor\ell/\log(2k)\rfloor\ge1 .
\]
A violation of \eqref{eq:tests} means $|\ip{f}{Q}|>\tau$ for some test $Q$ on an unknown set $T$ of at most $k$ variables. In this case we show that the search lists a candidate $Q'$ with $|\ip{f}{Q'}|\ge\gamma$. The candidate may differ from $Q$: any such correlation will suffice for an update. The integer $t$ is the number of coordinates we try to recover at a time.

Fix one violating test for the analysis before sampling the stage's tape. Orthogonality gives $\ip{f}{Q}=\sum_{S\subseteq T}\widehat f(S)\widehat Q(S)$. Our first task is to find small subsets of the contributing frequencies, even if no individual coefficient is large.

\paragraph{Finding the subsets.}
For $R\subseteq T$, $|R|\le t$, put
\[
        m_T(R)=\sum_{R\subseteq S\subseteq T}\widehat f(S)^2,
        \qquad \nu=2^{-6\ell}.
\]
There are at most $(2k)^t\le2^\ell$ such sets. In one trial, form a set $B$ by retaining each coordinate independently with probability $p=2^{-\lceil\log k\rceil}$. Fix the other coordinates to a fair string $z$. For any one $R$ as above,
\[
   \Pr[B\cap T=R]\ge(2k)^{-t}(1-1/k)^k\ge 2^{-\ell-2}.
\]
Write $f_{B,z}$ for the function of the free bits. On that event, the frequencies that become $R$ after restriction include all $S$ counted in $m_T(R)$. By \eqref{eq:restricted-fourier},
\[
   \E_z\widehat{f_{B,z}}(R)^2
      =\sum_{S:S\cap B=R}\widehat f(S)^2\ \ge\ m_T(R).
\]
If $m_T(R)\ge\nu$, the restricted coefficient has magnitude at least $\sqrt{\nu}/2$ with probability at least $\nu/2$, since its square is at most one. Invoke \cref{lem:bucket} on the restriction with length $t$, this threshold and failure probability $1/4$. Take the union $\mathcal L$ of the returned lists over $O(\ell 2^\ell/\nu)$ independent trials and include the empty set. For a suitable absolute constant, a union bound over the possible $R\subseteq T$ shows that except with probability $2^{-10\ell}$ the list contains every $R$ with $|R|\le t$ and $m_T(R)\ge\nu$. The list size and number of queries are $2^{O(\ell)}\poly(\log(2+n))$. Each full query is marginally uniform. None of these steps uses $T$.

Call $S\subseteq T$ good if every subset of $S$ of size at most $t$ belongs to the list. On success,
\begin{equation}\label{eq:lost}
    \sum_{S\subseteq T:\ S\ \mathrm{not\ good}}\widehat f(S)^2
       \le \sum_{R\subseteq T:\ |R|\le t,\ R\notin\mathcal L}m_T(R)
       \le 2^\ell\nu\le\tau^2/4 .
\end{equation}

\paragraph{Recovering enough variables.}
For the analysis, start with $I=\varnothing$. While some good $S$ has $|S\setminus I|\ge t$, adjoin any $t$ of these new variables to $I$. Each addition is on the list, so the learner can try the resulting $I$ by enumerating unions of at most $\lfloor k/t\rfloor$ list entries of size $t$. For this particular $I\subseteq T$ the set $\mathcal R$ of distinct remainders $S\setminus I$ of good frequencies is contained in $\mathcal L$ and has size at most $2^\ell$. We can now show why recovering $I$ suffices, even if it misses many variables of $T$.

Write $x_I$ for the bits indexed by $I$ and $z$ for a uniform assignment on $T\setminus I$. Expand $Q$ in parities on $T\setminus I$, retaining only the remainders in $\mathcal R$:
\[
     Q_A(x_I)=\E_z Q(x_I,z)\chi_A(z),\qquad
     \widetilde Q(x)=\sum_{A\in\mathcal R}\chi_A(x)Q_A(x_I).
\]
The summand indexed by $A$ retains exactly the Fourier coefficients of $Q$ with $S\setminus I=A$. Thus $Q-\widetilde Q$ has nonzero coefficients only on discarded sets in \eqref{eq:lost}. Since $\|Q\|_2\le1$, \eqref{eq:lost} and Cauchy--Schwarz give $|\ip{f}{Q-\widetilde Q}|\le\tau/2$. Some summand of $\widetilde Q$ therefore has absolute correlation at least $(\tau/2)2^{-\ell}=\gamma$ with $f$. Since $Q_A$ is an average of signed restrictions, some fixed assignment $z_*$ gives a candidate $Q'(x)=\chi_A(x)Q(x_I,z_*)$ with at least this absolute correlation.

For each candidate union of size at most $k$, try every $A$ on the list disjoint from the union and every such restricted test. Enumerate descriptions on at most $k$ abstract variables, mapping each to a distinct coordinate of the union or fixing it to a bit \emph{after decoding}. This adds at most $(k+2)^k$ choices. The total work for enumeration and decoding is bounded by
\[
  \poly(n)\,2^{O(k\log(2k))}
  \big(2^{O(\ell)}\poly(\log(2+n))\big)^{1+\lfloor k/t\rfloor}
   \le \poly(n)\,2^{O(k\log(2k))}.
\]
Indeed $\ell/t\le 2\log(2k)$, and $(\log(2+n))^j\le(2+n)2^{O(j\log(2+j))}$ by maximizing $x^j2^{-x}$.

\paragraph{Updating and checking the prediction.}
At each stage add to the candidates all $Q_c=\sgn(v-c)$ for $c\in[-1,1]\cap\gamma\mathbb Z$, and the two constant signs. Take $\sgn(0)=1$. On an independent common uniform sample estimate the correlations of all candidates with $f$ to accuracy $\gamma/4$. Conditional on the search, the candidate list is fixed independently of this sample. By Hoeffding's inequality, a deterministic cap of $2^{O(\ell)}\poly(\log(2+n))$ samples suffices with failure probability $2^{-10\ell}$, since $k\le2^{\ell-1}$ and we need only the logarithm of the enumeration bound. If no estimate has magnitude at least $3\gamma/4$, stop. Otherwise, for one such $Q'$ with estimated sign $\sigma$, set
\[
                  v\leftarrow\clip(v+\gamma\sigma Q').
\]
With accurate estimates, $\sigma\ip{f}{Q'}\ge\gamma/2$, hence $\sigma\ip{h-v}{Q'}\ge\gamma$. Write $v_{\mathrm{new}}$ for the updated prediction. Since $|Q'|\le1$ and clipping cannot increase the distance to $h$, we have
\[
   \|h-v_{\mathrm{new}}\|_2^2
   \le \|h-v\|_2^2-2\gamma\sigma\ip{h-v}{Q'}+\gamma^2
   \le \|h-v\|_2^2-\gamma^2 .
\]
All candidates take values in $\{-1,0,1\}$, so $v$ remains on the indicated grid. Thresholds of earlier predictions can be replayed by storing the threshold and comparing it with the current value during evaluation.

Cap the computation at $\lceil2/\gamma^2\rceil$ stages, returning the current function even on failure. Conditional on the past, the chance of a missed gap or inaccurate estimates at a stage is at most $2\cdot2^{-10\ell}$. A union bound gives failure probability at most $2^{-\ell}$. Otherwise the initial squared error of at most one forces stopping, and \eqref{eq:tests} follows from the search. At stopping $|\ip{h-v}{Q_c}|\le2\gamma$ for all thresholds and likewise for the constants. On the finite grid any nondecreasing $[-1,1]$-valued function is a convex combination of these signs: give each jump half its height and split the remaining weight between the constants. This proves \eqref{eq:self}.

All random choices can be made in advance, with fresh independent choices for each stage. Reserve the full list for every stage even if the algorithm stops early. Each evaluation of $f$ needs one value of $h$ at a location specified by that stage's tape. For a restriction trial, pad the parity search to a fixed length using unused uniform points on $B$. Conditional on $B$, the free coordinates of each query are uniform independently of the fair fixing $z$, proving marginal uniformity on the whole cube. The caps and the stored update list give the claimed costs and precision.
\end{proof}

%% file: sections/reconstruction.tex
\section{Reducing the learning problems to narrow CNFs}\label{sec:reduction}

\subsection{A common bound for one grid}
We can now combine the representation of a restricted CNF from \cref{sec:reverse} with the line procedure from \cref{sec:search}. To include deeper circuits, we analyze a random line in two steps. First we leave each bit free with probability $1/\beta$ to obtain a sum of width-$w$ CNFs. Then we leave a fraction of order $D/w$ of the remaining bits free to reduce the width to $D$. Both restrictions act independently on the available bits and set each fixed bit fairly. Their free probabilities multiply. For a comparator already given by a width-$w$ DNF or CNF we take $\beta=1$, skipping the first step.

In the next lemma $M$ and $\xi$ bound the expected absolute coefficient sum and error \emph{after the first step}. We will derive the corresponding bounds $A$ and $E$ of \cref{prop:grid} after both steps.

\begin{lemma}[Cost and accuracy of one reconstruction]\label{lem:reduce}
Suppose $\|P\|_\infty\le H_P$ with $H_P\ge1$. Let $\beta\ge1$ be a power of two. Under a restriction $\sigma$ with free probability $1/\beta$, suppose that
\begin{equation}\label{eq:before}
 P|_\sigma=\sum_i a_i F_i+e_0,\qquad
 \E\sum_i|a_i|\le M,\qquad \E\|e_0\|_1\le\xi ,
\end{equation}
where the $F_i$ are CNF indicators of width at most $w\ge2$, including constants. Choose integers $D,u$ with
\begin{equation}\label{eq:blocks}
  2\le D\le w,\qquad b=\beta\,\pi(64w/D),\qquad
  u\ge\max\{64D,\log b\},\qquad k=2^{36D}u .
\end{equation}
For every bounded $g$ there is a grid reconstruction satisfying
\begin{align}
  \E|\ip{P}{g-\mathcal H(g)}| &\le \rho_*,\qquad
  \E[\mathcal P(a\mathcal H(g))-\mathcal P(ag)]\le a\rho_*,\nonumber\\
  \rho_*&=b\left(2M2^{-2u}+4M2^{-u}+2\xi+(2H_P+3)2^{-3u}\right)
  \label{eq:common-error}
\end{align}
for the potentials and scales in \cref{prop:grid}. The number of values of $g$ is at most $\poly(n)2^{O(bu)}$. Construction and evaluation each cost at most
\begin{equation}\label{eq:common-cost}
          \poly(n)\,2^{O(bu+k\log(2k))}
\end{equation}
up to a polynomial factor in the bit length of the input values. Only $b,u,k$ and the input dimension are needed to choose the tapes.
\end{lemma}

\begin{proof}
After $\sigma$, independently restrict its remaining coordinates with free probability $p=1/\pi(64w/D)$. The composite restriction has exactly the law of a random line. In \eqref{eq:before} one may use additional choices made before this last restriction. The algorithm samples only the partition and the tapes.

Conditional on the first step, \cref{lem:reverse} applies to each $F_i$ since $64pw\le D$. Its signed sum has at most two summands in expectation, each of width at most $D$. For each summand \cref{lem:describe} gives at most $2^u$ tests of length at most $k$, with a total approximation error of at most $2^{-u}$. Thus the contribution of $a_i F_i$ is at most $2|a_i|2^u$ to the expected absolute coefficient sum and at most $2|a_i|2^{-u}$ to the expected error. Summing gives \eqref{eq:representation} with
\[
              A=2M2^u,\qquad E=\xi+2M2^{-u}.
\]
Indeed, the expected $L_1$ norm of $e_0$ is unchanged by the last restriction, since a uniform completion is uniform before that restriction. Independence between different summands is unnecessary.

The $2^u$ tests per summand explain why we need finer precision in matching correlations than in approximating the CNF. Take $\ell=3u$ in \cref{lem:local} on every line. The range $16\le3u\le k\le2^{3u-1}$ follows from $D\ge2$ and $u\ge64D$. We obtain \eqref{eq:match} and \eqref{eq:calibration} with $\eta=2^{-3u}$. Substituting in \eqref{eq:grid} and \eqref{eq:convex-grid} and using a common upper bound gives \eqref{eq:common-error}.

There are $\kappa=2^{O(u)}\poly(\log(2+n))$ values per block. Since $\log b\le u$, the bound $(\log(2+n))^{O(b)}\le(2+n)2^{O(b\log(2b))}$ gives $\kappa^{2b}\le\poly(n)2^{O(bu)}$. By \eqref{eq:eval}, at most $b\kappa^b$ calls each take time $\poly(n)2^{O(k\log(2k))}$, proving \eqref{eq:common-cost}. The same bound therefore covers evaluating a stored reconstruction at every point of another grid of the same dimensions. The output of each line has $O(u)$ fractional bits.
\end{proof}

For later use, the two estimates below follow by substitution in \eqref{eq:common-error}. For the agnostic case we may use a small first-step error, while in the realizable case we will obtain an exact first step with a larger coefficient bound:
\begin{align}
    M=3,\ H_P=1,\ \xi\le2^{-u}
      &\quad\Longrightarrow\quad \rho_*\le16b2^{-u},
        \label{eq:agn-cost}\\
    M\ge H_P\ge1,\ \xi=0
      &\quad\Longrightarrow\quad \rho_*\le8bM2^{-u}.
        \label{eq:real-cost}
\end{align}
The first bounds \eqref{eq:rho} for a comparator whose restricted sign is $\pm(1-2F)$ except on rare restrictions. The second permits a large sum of weights, as arises when we represent the top gate by a threshold.

%% file: sections/restrictions.tex
\subsection{Removing layers of a circuit}\label{sec:layers}

We describe two ways to obtain \eqref{eq:before}. For agnostic learning, discarding a small probability of bad restrictions keeps the coefficient sum bounded by a constant. For realizable learning we can afford a polynomial in the circuit size in that sum, and use an exact expansion instead. The latter keeps the number of blocks independent of the requested accuracy.

\paragraph{Layering.}
Number the layers from the literals upward, so layer one consists of the bottom gates. The \emph{bottom width} is the largest number of literals entering any one of these gates. For a circuit of depth at most $h$ and size at most $s$, put
\[
     m_h=8(h+1)(s+1)^2,\qquad \ell_h=\lceil\log(2m_h)\rceil .
\]
We may assume $h$ layers with at most $m_h$ gates, with every edge going to the next layer. Indeed, a unary gate has one input and simply copies it. Use these gates to subdivide edges between gates as needed and to pad the output. At a gate above layer one, group all its direct literal inputs into a single bottom gate of the same type and connect it by a chain of unary gates. There are at most $s^2$ distinct edges between gates and at most $s$ such groups of literals. Literal and constant circuits are immediate. In either argument below, if the bottom width is $t$, each gate one layer above the bottom is a width-$t$ CNF or DNF: children of the same type can be flattened into literals.

\input{sections/switching}

\paragraph{Using the common tree.}
At a leaf of the common tree, write each remaining depth-$r$ decision tree as a width-$r$ DNF by listing its accepting paths, or as a width-$r$ CNF by forbidding its rejecting paths. For example, if the parent is an OR, use the DNF: its OR can be merged directly into the parent, leaving just ANDs of literals below it. For an AND parent use the CNF. When a gate has several parents we choose separately at each use. This removes one layer. The number of gates above the new bottom layer remains bounded by $m_h$, even though the bottom layer itself may grow.

The next two lemmas differ in what we do with the common tree. First we bound its depth for one gate at a time, so we can incorporate the whole tree into the new bottom two layers.

\begin{lemma}[One surviving formula]\label{lem:one}
Let $C$ be the sign of a layered depth-$h$ circuit as above with bottom width at most $w\ge2$. For $h\ge2$, \eqref{eq:before} holds for $P=C$ with
\[
   \beta=\pi(512w)^{h-2},\qquad M=3,\qquad
   \xi=(h-2)m_h\,8^{1-w}.
\]
\end{lemma}
\begin{proof}
Apply $h-2$ fresh restrictions with free probability $1/\pi(512w)$ on the remaining bits. In each round use \eqref{eq:switch} with family size one and $j=w-1$ on each gate immediately above the bottom layer. A tree of depth at most $w-1$ with residual depth one gives total depth at most $w$. Conditional on prior success, each gate fails this test with probability at most $8^{1-w}$. Take a union bound and remove a layer on success. At depth two the sign is $\pm(1-2F)$ for a width-$w$ CNF $F$, giving coefficient sum at most three. On failure assign the entire restricted sign to $e_0$, whose norm is then one. This gives the claimed expected error. When $h=2$ there are no preliminary restrictions.
\end{proof}

For the second construction we use a single tree for all gates immediately above the bottom. Every assignment follows exactly one root-to-leaf path. We can therefore express the circuit as a sum over leaves, multiplying each leaf function by the indicator that the input follows its path. Controlling the expected number of leaves now suffices, even if some trees are very deep.

\begin{lemma}[An exact signed sum]\label{lem:many}
For every depth-at-most-$h$ circuit indicator $C$ with $h\ge2$ and size at most $s$, \eqref{eq:before} holds for $P=C$ with
\[
    w=\ell_h,\qquad
    \beta=\pi(512)\,\pi(512\ell_h)^{h-2},\qquad
    M=2(1+4m_h)^{h-1},\qquad \xi=0.
\]
\end{lemma}
\begin{proof}
Start with the layered circuit and insert a dummy layer of unary gates immediately above the literals. There are now $h+1$ layers, the bottom width is one, and only the dummy layer may have size depending separately on $n$. For a current bottom width bound $t$ take a fresh restriction with free probability $1/\pi(512t)$. Apply \eqref{eq:switch} to the family of at most $m_h$ gates above the bottom layer. The common tree with residual depth at most $\ell_h$ satisfies
\[
  \Pr[J>j]\le m_h 8^{-j},\qquad
  \E 2^J=1+\sum_{j\ge0}2^j\Pr[J>j]\le1+4m_h .
\]
Expand over its leaves, multiplying each leaf function by the indicator of its path, a conjunction of unit clauses. In the leaf function the path variables have been fixed. Remove one layer as above, obtaining bottom width at most $\ell_h$.

Repeat for $h-1$ rounds in all, first with $t=1$ and then with $t=\ell_h$. At each round use the same fresh restriction for all current summands, including their path indicators. Conditional on the past, on any one leaf the restriction on its remaining bits has the required product law. The path indicator either vanishes or remains a conjunction of units. Linearity of expectation bounds the expected number of summands at depth two by $(1+4m_h)^{h-1}$. Each summand is a path indicator times a CNF $F$ or times $1-F$. Absorb the path into $F$ as units; in the latter case also keep the path indicator by itself. This gives the factor two and an exact identity. The product of the free probabilities is $1/\beta$.
\end{proof}

%% file: sections/switching.tex
\paragraph{Simplifying several formulas at once.}
A decision tree branches on one free bit at each node. Its depth is the maximum number of queries on a path. A \emph{common partial decision tree} for a family of formulas makes the same initial queries for all formulas on a given input. At each leaf we allow each formula its own tree on the remaining bits. The point is to make all of these remaining trees shallow. They will let us switch between DNF and CNF representations as needed to merge layers.

We use the common partial decision tree lemma of H{\aa}stad~\cite[Lemma~3.8]{Hastad} in the form given by Tal~\cite[Lemma~15]{Tal}. We include the encoding argument from~\cite[Section~7]{Tal} to specify exactly what we need from the restriction.

\begin{lemma}[Common partial decision tree]\label{lem:switch}
Given $m\ge1$ width-$t$ DNFs or CNFs, $t\ge1$, apply a restriction of free probability $p$. Let $J$ be the least depth of a single decision tree such that at every leaf each restricted formula has a decision tree of its own of depth at most $a=\lceil\log(2m)\rceil$. Then for integers $j\ge0$,
\begin{equation}\label{eq:switch}
              \Pr[J>j]\le m(49pt)^j .
\end{equation}
\end{lemma}
\begin{proof}
Complement the CNFs so all formulas are DNFs. Fix the order of terms and of the distinct literals within each consistent term. The canonical tree of a DNF finds its first term that is still possible, queries all its free variables, and repeats if the term is false. It stops with one on a satisfied term and with zero if no term is possible.

Construct a common tree in phases. If every canonical tree has depth at most $a$, stop. Otherwise choose one of depth greater than $a$ and a longest path in it. In this phase query the entire sequence of variables on that path, in order, for \emph{every} sequence of answers. At each resulting node start a new phase under the actual answers. The answers on the chosen canonical path, called the local answers, can differ from the actual ones. Each phase uses at least $a+1$ fresh variables.

Suppose $J>j\ge1$. Fix a path of length greater than $j$ in this common tree and keep its first $j$ queries. Encode the initial restriction $\sigma$ by filling these $j$ stars to give a new restriction $\sigma'$. Fill each star to satisfy its literal in the term that caused the corresponding canonical query. Record:
\begin{itemize}
\item the formula index in each phase, padding the index list to $\lceil j/(a+1)\rceil$ entries;
\item for each query, its position within its term, the local and actual answers, and one of three markers: continue the term, end the term, or end the phase. End the last phase at query $j$.
\end{itemize}
To decode, scan the indicated formula for the first still possible term. All earlier terms were already false when it was chosen. It remains possible because its free positions were filled to satisfy it, with any unrecorded positions in the last, possibly truncated, term still free. The recorded positions identify the queried variables. Replace their values by the local answers and continue to the next term. At a phase boundary change all answers in that phase to the actual ones. This restores the state at the start of the next phase except for the future satisfying fillings, so the same reasoning applies inductively. Finally restore all identified variables to stars to recover $\sigma$.

For fixed recorded data this map is injective and $\Pr[\sigma]/\Pr[\sigma']=(2p/(1-p))^j$. We may take $0<p<1/49$, since the other cases are immediate. Summing over the data bounds the failure probability by
\[
  m^{\lceil j/(a+1)\rceil}(12t)^j
       \left(\frac{2p}{1-p}\right)^j
     \le m\left(\frac{48pt}{1-p}\right)^j\le m(49pt)^j ,
\]
using $m^{1/(a+1)}\le2$. The case $j=0$ is trivial.
\end{proof}

%% file: sections/agnostic.tex
\section{Proofs of the learning theorems}\label{sec:proofs}

\Cref{alg:dnf} gives the full learner outlined in \cref{alg:dnf-overview}. Recall that $\pi(t)$ rounds $t$ up to a power of two. For a width bound $w_0$ in place of $s$, use $U=w_0+\lceil\log(1/\eps)\rceil$. For deterministic labels a single query per grid position suffices.

The procedure $\mathsf{Eval}$ implements \eqref{eq:eval}. Each call to $\Line$ in direction $j$ starts at the beginning of the same tape $\omega_j$. The tape specifies the restrictions, parity searches and independent estimation samples for every stage, as in \cref{lem:local}. Thus every value of $h$ needed by $\Line$ is in the array passed to it. We break ties in a fixed order.

If the winning trial has $a_i>1$, the circuit stores only the grid and array from round $a_i-1$, the scale and the threshold. If $a_i=1$, it uses the zero score. Prediction requires no further queries.

\begin{algorithm}[p]
\caption{Agnostic learning of DNFs with nonadaptive membership queries}
\label{alg:dnf}
\SetKwProg{Fn}{Function}{:}{}
\KwIn{Dimension $n$, term bound $s\ge1$, $0<\eps,\delta\le1/2$ and membership queries to the label oracle.}
\KwOut{A deterministic circuit $H$. With probability at least $1-\delta$, $\err(H)\le\err(C)+\eps$ for every DNF $C$ with at most $s$ terms.}
\BlankLine
\textbf{Parameters.} Set $U=\lceil\log(2s/\eps)\rceil$, $w=U+2$, $D=\max\{2,\lfloor(\log w)/288\rfloor\}$ and $b=\pi(64w/D)$.\;
Set $\lambda=\pi(16/\eps)$, $T=\lambda^2$, $J_0=\lceil(10/\eps)\ln(2/\delta)\rceil$ and $N=\lceil(32/\eps^2)\ln(4J_0/\delta)\rceil$.\;
Set $u=\max\{64D,\lceil\log(64b\lambda^3)\rceil\}$, $k=2^{36D}u$, $\ell=3u$ and $m=2\ell+2+\log\lambda$.\;
\BlankLine
\For{each trial $i\in[J_0]$ and round $a\in[T]$}{
  Draw a fresh partition by assigning each variable independently and uniformly to one of $b$ blocks.\;
  On each block $B_j$, draw an independent tape $\omega_j$ as in \cref{lem:local} with parameters $k,\ell$. Let $A_j$ be its list.\;
  Store $\mathcal G_{i,a}=A_1\times\cdots\times A_b$ with its blocks and tapes.\;
}
Independently draw $N$ uniform validation inputs with replacement.\;
In one batch, request $\lambda^2$ fresh labels per grid position and one fresh label per validation input.\;
\BlankLine
\For{$i=1,\ldots,J_0$}{
  For each distinct $x$ in this trial's grids, average the $\lambda^2$ labels at its first occurrence. Use this value $f_i(x)$ at every occurrence in the trial.\;
  Set $V_{i,0}\equiv0$.\;
  \For{$a=1,\ldots,T$}{
    Store $g_{i,a}(z)=(V_{i,a-1}(z)+f_i(z))/a$ at each position $z\in\mathcal G_{i,a}$.\;
    Define $V_{i,a}(x)=a\,\mathsf{Eval}(\mathcal G_{i,a},g_{i,a},x)$.\;
  }
  Draw $a_i\in[T]$ and $J_i\in[2^{m+1}]$ independently and uniformly. Set $\theta_i=2^{-m}J_i-1$.\;
  Set $H_i(x)=\sgn(\clip(V_{i,a_i-1}(x)/\lambda)-\theta_i)$.\;
}
\Return a circuit for the $H_i$ with the fewest validation mistakes, breaking ties by smallest index.\;
\BlankLine
\Fn{$\mathsf{Eval}(\mathcal G,g,x)$}{
  Read the blocks, lists and tapes from $\mathcal G$. Let $U_0$ be the stored array of $g$.\;
  \For{$j=1,\ldots,b$}{
    For each suffix $t\in A_{j+1}\times\cdots\times A_b$, set $U_j(t)=\Line_{\omega_j}[U_{j-1}(\cdot,t)](x^{(j)})$.\;
  }
  \Return the single entry of $U_b$.\;
}
\BlankLine
\Fn{$\Line_\omega[h](z)$}{
  Set $v\equiv0$, $\gamma=2^{-2\ell-2}$ and $t=\lfloor\ell/\log(2k)\rfloor$.\;
  \For{at most $\lceil2/\gamma^2\rceil$ stages}{
    Set $f=(h-v)/2$ and $\mathcal L=\{\varnothing\}$. Start with an empty candidate list.\;
    \For{each restriction on this stage's tape, with free probability $1/\pi(k)$}{
      Apply the parity search of \cref{lem:bucket} to the restricted $f$ with length bound $t$, threshold $2^{-3\ell-1}$ and failure probability $1/4$. Add the returned supports to $\mathcal L$.\;
    }
    \For{each union $I$ of at most $\lfloor k/t\rfloor$ listed $t$-sets}{
      Decode all tests of \cref{lem:local} of length at most $k$ on $k$ formal variables. In every possible way, fix some variables to bits and map the rest to distinct coordinates of $I$.\;
      Multiply each resulting test by each $\chi_A$ with $A\in\mathcal L$ disjoint from $I$ to obtain candidates.\;
    }
    Add both constant signs and all $\sgn(v-c)$ for $c\in[-1,1]\cap\gamma\mathbb Z$ to the candidates.\;
    Estimate $\ip{f}{Q'}$ for every candidate $Q'$ on this stage's reserved sample. Choose the $Q'$ whose estimate $e$ has largest absolute value.\;
    \lIf{$|e|<3\gamma/4$}{\Return $v(z)$}
    Set $v\gets\clip(v+\gamma\,\sgn(e)Q')$.\;
  }
  \Return $v(z)$.\;
}
\end{algorithm}

\subsection{Agnostic learning of DNFs and circuits}\label{sec:agnostic-proof}

\begin{proof}
We prove \cref{thm:dnf,thm:agnostic-ac} together. Fix a single optimal comparator for the label distribution. Use $\alpha=\eps/2$ in \cref{sec:potential}, so that $\lambda=\pi(16/\eps)$. We reserve the remaining $\eps/2$ for truncating the comparator's bottom gates. For DNFs and CNFs take $d=2$. Recall $U=\lceil\log(2s/\eps)\rceil$ for a size bound. We choose a bottom width $w=\Theta_d(U)$. To explain the parameters, the $d-2$ layer removals determine $\beta$, and the final width reduction determines $b/\beta$. We take $D$ large enough to save a factor of order $\log w$ in $b$ while keeping $2^{36D}$ at most a constant times $w^{1/8}$. Finally we choose $u$ so that the bound $16b2^{-u}$ in \eqref{eq:agn-cost} meets the tolerance $1/(2\lambda^3)$ of \cref{prop:criterion}. Explicitly,
\begin{align}
  D&=\max\{2,\lfloor(\log w)/288\rfloor\},\qquad
  \beta=\pi(512w)^{d-2},\qquad b=\beta\,\pi(64w/D),\nonumber\\
  u&=\max\{64D,\lceil\log(64b\lambda^3)\rceil\},\qquad
  k=2^{36D}u .
  \label{eq:agnostic-params}
\end{align}
These parameters obey \eqref{eq:blocks}. In particular, $u=\Theta_d(\log(2w)+\log(1/\eps))$.

\paragraph{DNFs and CNFs.}
Take $w=U+2$. In a DNF delete contradictory terms and repeated literals, then omit all terms wider than $w$. Their total measure is at most $s2^{-w}\le\eps/2$. For a CNF apply this operation to its complement. When a width bound is given instead of a size bound, take $U$ as in \cref{thm:dnf} and again use $w=U+2$; no truncation is needed. In all cases the resulting comparator $C$ has risk at most $\opt_{\mathcal C}+\eps/2$ and has the form $\pm(1-2F)$ for a width-$w$ CNF indicator $F$. Thus \eqref{eq:before} holds with $\beta=1$, $M=3$, and $\xi=0$. The proof for this case uses no circuit switching theorem.

\paragraph{Fixed-depth circuits.}
For \cref{thm:agnostic-ac}, layer the comparator as in \cref{sec:layers}. Choose the first power of two $w\ge U$ such that, using $u$ from \eqref{eq:agnostic-params},
\begin{equation}\label{eq:choose}
     m_d2^{-w}\le\eps/2,\qquad (d-2)m_d\,8^{1-w}\le 2^{-u}.
\end{equation}
Such a choice exists with $w=O_d(U)$: $\log m_d=O_d(U)$ and $u=O_d(\log(2w)+\log(1/\eps))$. Simplify literals at each bottom gate and replace gates wider than $w$ by zero for AND and one for OR. The probability that any replacement changes a value is at most $m_d2^{-w}$. The resulting sign comparator $C$ has risk at most $\opt_{\mathcal C}+\eps/2$. \Cref{lem:one} and \eqref{eq:choose} give \eqref{eq:before} for $C$ with $M=3$ and $\xi\le2^{-u}$.

\paragraph{Risk and cost.}
In either case, $H_P=1$ and \eqref{eq:agn-cost} gives
\[
             \rho_*\le16b2^{-u}\le1/(2\lambda^3).
\]
Apply \cref{prop:criterion} and its validation procedure with fresh grids. With probability at least $1-\delta$, the selected predictor has risk at most $\err(C)+\alpha\le\opt_{\mathcal C}+\eps$.

Since $w=\Theta_d(U)$ and $u=O_d(U)$, \eqref{eq:agnostic-params} gives
\[
    b=\Theta_d\!\left(\frac{U^{d-1}}{\log(2U)}\right),\quad
    2^{36D}=O(U^{1/8}),\quad
    k\log(2k)=O_d(U^{1/8}u\log(2U))=O_d(bu).
\]
The absolute constant in the middle estimate allows the range where $D=2$. Thus \eqref{eq:common-cost}, including the work for storing successive grids, is $\poly(n)2^{O_d(bu)}$ per round. The number of rounds, averages per point, trials and validation examples contribute only polynomial factors in $1/\eps$ and $\log(1/\delta)$. They fit the claimed bound since $u\ge\log(1/\eps)$. Finally
\[
     bu=O_d\!\left(U^{d-1}
         \left(1+\frac{\log(1/\eps)}{\log(2U)}\right)\right),
\]
giving \eqref{eq:dnf} for $d=2$ and \eqref{eq:agnostic-ac} in general.

In the first direction of round $a$, all input values have a common denominator $a\,2^{O(u)}$ by \eqref{eq:round}. Each call to $\Line$ returns a multiple of $\gamma=2^{-2\ell-2}$, the step size in the proof of \cref{lem:local}. Since $a$ is an integer and $\lambda$ is a power of two, $q(V_{i,a})$ is a multiple of $\gamma/\lambda=2^{-m}$. Thus the threshold in \cref{alg:dnf} implements the exact rounding rule of \cref{sec:potential}. Exact rational sums and comparisons take polynomial overhead. All loop bounds hold even on unsuccessful tapes. Fixing the stored arrays, tapes and training choices in the evaluation algorithm gives a deterministic classical circuit with polynomial overhead.
\end{proof}

%% file: sections/realizable.tex
\subsection{Realizable learning of thresholds and circuits}\label{sec:real-proof}

For realizable labels each trial uses just one grid. Store the labels on that grid and predict the sign of $\mathsf{Eval}$ in \cref{alg:dnf}. Draw all grids and validation inputs before requesting any labels, and select a trial as in \cref{cor:margin}. The variant in \cref{sec:parities} changes the line procedure to match only parities.

For a threshold we apply the exact expansion to each child. The cost depends on the total absolute weight $W$ and permits arbitrarily many children. Recall $L=\lceil\log(2s)\rceil$ and $R=\log(2+L)$. For children of depth $h$, $m_h$ bounds the size after layering and $\ell_h=\lceil\log(2m_h)\rceil$ is the width given by \cref{lem:many}. We can now choose the width $D$ to trade fewer blocks against more work on each line. The required accuracy comes from $8bM2^{-u}$ in \eqref{eq:real-cost}, where $M$ includes the weights of all children.

\begin{theorem}[Trading block size for line computation]\label{thm:trade}
Fix $h\ge2$. Suppose $Y$ admits \eqref{eq:margin}, with each indicator $C_i$ computed by a circuit of depth at most $h$ and size at most $s$. Given bounds on $s,W$ and the depth, choose an integer $D$ and the other parameters as follows:
\begin{align*}
  w&=\ell_h,\qquad \beta=\pi(512)\,\pi(512w)^{h-2},\qquad
  M=2W(1+4m_h)^{h-1},\\
  2&\le D\le w,\qquad b=\beta\,\pi(64w/D),\qquad
  u=\max\{64D,\lceil\log(256bM/\eps)\rceil\}.
\end{align*}
One can learn $Y$ to error $\eps$ with probability at least $1-\delta$ using $\poly(n,\log(1/\delta))2^{O(bu)}$ nonadaptive queries. Training time, output size and prediction time are each at most
\begin{equation}\label{eq:trade}
     \poly(n,\log(1/\delta))\,2^{O(bu+k\log(2k))},
       \qquad k=2^{36D}u .
\end{equation}
\end{theorem}
\begin{proof}
Use the same initial restriction for every child of $P$ in \eqref{eq:margin}. Apply \cref{lem:many} to each child, keeping the constant as a width-zero CNF. By linearity of expectation and the weight bound, \eqref{eq:before} holds for $P$ with the stated $M$ and $\xi=0$. We may take $H_P=W$, so \cref{lem:reduce} and \eqref{eq:real-cost} give
\[
            \E|\ip{P}{Y-\mathcal H(Y)}|
                 \le 8bM2^{-u}\le\eps/32 .
\]
Apply \cref{cor:margin}. The time bound follows from \eqref{eq:common-cost}, including evaluation on the validation set. The extra polynomial factor in $1/\eps$ fits in $2^{O(bu)}$. Here all lines start with signs or outputs of earlier lines; the precision and circuit compilation bounds of \cref{sec:agnostic-proof} apply directly.
\end{proof}

\begin{proof}
For \cref{thm:main}, use the representation from \cref{sec:margin} with $h=d-1$ and $W=2s+3$. In \cref{thm:trade} take
\[
             D=\max\{2,\lfloor(\log w)/288\rfloor\}.
\]
Since $w=\Theta_d(L)$ we have $D=\Theta_d(R)$, $b=\Theta_d(L^{d-2}/R)$, $u=\Theta_d(U)$ and $2^{36D}=O_d(L^{1/8})$. In particular $k\log(2k)=O_d(L^{1/8}U\log(2U))$. Substitution in \eqref{eq:trade} gives the second option in \eqref{eq:main}. The first option follows from \cref{thm:threshold} in \cref{sec:parities}, which uses more blocks and matches only parities. The learner can choose the smaller expression using its input parameters. For polynomial size and inverse-polynomial error, the second expression gives the stated asymptotic bound.
\end{proof}

%% file: sections/discussion.tex
\subsection{Accuracy and the remaining questions}\label{sec:limits}

In the grid exponent $bu$, greater depth costs more blocks and higher accuracy costs more points per block. For agnostic DNFs we need $b2^{-u}=O(\eps^3)$. We take $u=O(\log(2b))$ at constant error and $u=\Theta(\log(2s))$ at $\eps=s^{-\Theta(1)}$. In the latter case we get $2^{O(\log^2(2s)/\log\log(4s))}$ time up to polynomial factors. For $s=n$, \cref{prop:grid-size} shows that this exponent is necessary even for one grid if we use \eqref{eq:grid} with our tests.

The same cost arises at constant realizable error for a depth-three OR with order $s$ children. Even if each child is already a narrow CNF, the margin representation has total absolute weight of order $s$. To use \eqref{eq:real-cost} we take $2^{-u}$ of order $\eps/(bM)$, where $M$ accounts for the entire sum. Thus the grid pays for high accuracy on each child even when the desired error at the output is constant.

This leaves two questions:
\begin{enumerate}[label=\arabic*.]
\item Can one make the agnostic DNF running time polynomial jointly in $n,s,1/\eps$, as asked by Gopalan, Kalai, and Klivans~\cite{GKKquestion}?
\item Can one learn polynomial-size depth-$d$ circuits at inverse-polynomial realizable error in time $2^{O_d(\log^{d-1-c}n)}$ for a fixed $c>0$?
\end{enumerate}
For the second question, the tradeoff in \cref{thm:trade} suggests where a further improvement might come from. In the present construction the description length $2^{36D}u$ limits $D$ to order $\log L$ at depth three. A procedure matching width-$D$ CNFs to error $2^{-u}$ with $2^{O(u)}\poly(\log(2+n))$ labels and $\poly(n)2^{O(u\,\poly(D)\log(2u))}$ time, including evaluation, would allow $D$ to be a small power of $L$ in the realizable argument. The search in \cref{sec:local} leaves this problem open.

%% file: sections/parities.tex
\section{A simpler grid using only parities}\label{sec:parities}

We now prove the first bound in the minimum in \cref{thm:main}. The idea is to increase the number of blocks by a factor of order $\log(2+L)$, where $L=\lceil\log(2s)\rceil$. The smaller blocks let us represent each child on a random line directly as a sum of parities with small expected absolute coefficient sum. Then the parity search of \cref{sec:fast} suffices. We avoid enumerating descriptions, and the dependence on the total weight $W$ in \eqref{eq:margin} is logarithmic within the exponent.

\begin{lemma}[Matching short parities]\label{lem:match}
For any fixed bounded function $g$ on $\F^n$, integer $t\ge1$ and dyadic $0<\eta\le1/4$, there is a line algorithm satisfying \eqref{eq:match} for all $\chi_S$ with $|S|\le t$. It uses $\poly(t,1/\eta,\log(2+n))$ nonadaptive, marginally uniform queries. Its construction and evaluation time are polynomial in $n,t,1/\eta$ and the input precision.
\end{lemma}
\begin{proof}
Start at $v=0$. In each stage apply \cref{lem:bucket} to $(g-v)/2$ with length $t$ and threshold $\eta/2$. On an independent uniform sample estimate $\ip{g-v}{\chi_S}$ for every listed $S$ to accuracy $\eta/4$. Stop if all estimates have magnitude below $3\eta/4$. Otherwise, for one passing estimate with sign $\sigma$, set $v\leftarrow\clip(v+\sigma(\eta/2)\chi_S)$. With accurate estimates and a successful search, each update decreases $\E(g-v)^2$ by at least $\eta^2/4$, and stopping gives \eqref{eq:match}. Cap the number of stages at $N=\lceil8/\eta^2\rceil$. Give each search and each estimation step failure probability $\eta/(2N)$. Conditional on the past the residual is fixed, and Hoeffding's inequality only requires a logarithmic dependence on the list size. A union bound yields success probability $1-\eta$. All query points can be fixed in advance since each residual value uses one value of $g$ at the point specified by the fresh tape. Store the list of clipped updates to evaluate $v$.
\end{proof}

\paragraph{Bounding the cost of the parity representation.}
The degree of $\chi_S$ is $|S|$; the degree of a nonzero function is the largest degree of a parity with a nonzero coefficient. For the parity dictionary we need to control both the absolute sum of the coefficients and the cost of omitting high degrees. Weighting each absolute coefficient by $4^{|S|}$ achieves both: the unweighted sum above degree $t$ is at most $4^{-t}$ times the weighted sum.

For a child of depth $h$ this bound under restriction also follows from the degree shrinkage theorem of Tal~\cite[Theorem~2(1)]{Tal} at a sufficiently small constant times $L^{1-h}$ free probability. Indeed, a degree-$a$ Boolean indicator has Fourier coefficients in $2^{-a}\mathbb Z$: substitute $x_i=(1-\chi_{\{i\}})/2$ into its integer multilinear polynomial. Every nonzero coefficient thus has magnitude at least $2^{-a}$, so Parseval bounds the absolute sum by $2^a$ and the weighted sum by $8^a$. We give a direct proof using the same common trees as in \cref{lem:many}.

\begin{lemma}[Weighted Fourier sum on a random line]\label{lem:weighted}
Let $C$ be a circuit indicator of depth at most $h\ge2$ and size at most $s$. With $\ell=\ell_h$ from \cref{sec:layers}, put
\[
      b=\pi(512)\,\pi(512\ell)^{h-1},\qquad K_h=60\cdot 2^{h-1}.
\]
Under a restriction $\sigma$ of free probability $1/b$,
\[
      \E_\sigma\A_4(C|_\sigma)\le K_h,\qquad
      \A_4(f)=\sum_S 4^{|S|}|\widehat f(S)|.
\]
\end{lemma}
\begin{proof}
The norm $\A_4$ is multiplicative for products on disjoint sets of variables by factorization of the Fourier coefficients. A literal indicator has norm $5/2$. A depth-$r$ decision tree with indicator values has norm at most $5^r$ by expanding it into at most $2^r$ accepting path indicators.

Use the $h-1$ rounds in \cref{lem:many} and one final restriction with free probability $1/\pi(512\ell)$. Work backwards from this last round. Its input at any leaf is a single width-$\ell$ CNF or DNF. By \cref{lem:switch} with $m=1$ it has, after restriction, a tree of depth at most $J+1$ with $\Pr[J>j]\le8^{-j}$. The expected norm is at most
\[
       5\E 5^J\le 5\left(1+4\sum_{j\ge0}(5/8)^j\right)<60 .
\]

Now suppose that for every possible leaf function of a preceding round, the expected norm after the remaining rounds is at most $B$. Condition on the current restriction and its common tree, of depth $J$. Each leaf contributes its path indicator times its leaf function. They involve disjoint variables and so receive independent future restrictions. If the remaining free probability is $q$, each path literal has expected final norm $(1-q)/2+5q/2=(1+4q)/2$: a fixed literal is either zero or one. Consequently a path of length $r$ contributes at most $B2^{-r}(1+4q)^r$ in expectation. The weights $2^{-r}$ sum to one over the leaves. This is where we avoid paying for the number of leaves in the bound for a small total weight $W$.

It remains to average $B(1+4q)^J$ over the current restriction. Put $z=1+4q\le1+1/(128\ell)$, since the final restriction is still to come. From $\Pr[J>j]\le m_h8^{-j}$ we have
\[
  \E z^J=1+(z-1)\sum_{j\ge0}z^j\Pr[J>j]
     \le z^\ell+(z-1)m_h\frac{(z/8)^\ell}{1-z/8}<2 ,
\]
using $m_h\le2^{\ell-1}$. Each of the $h-1$ preceding rounds therefore costs a factor of at most two, proving the lemma.
\end{proof}

\begin{theorem}[Thresholds using parities]\label{thm:threshold}
Under the assumptions of \cref{thm:trade}, take $b=\Theta_h(L^{h-1})$ as in \cref{lem:weighted}. One can learn $Y$ with the same success and access guarantees at cost
\begin{equation}\label{eq:threshold}
      \poly(n,\log(1/\delta))\,2^{O(b\log(2bW/\eps))}.
\end{equation}
\end{theorem}
\begin{proof}
Expand $P$ in parities on each random line and put all frequencies above degree $t$ into the error term. Its $L_1$ norm is at most the sum of the corresponding absolute coefficients, which is at most $4^{-t}\A_4(P_{j,z})$. \Cref{lem:weighted} and \eqref{eq:margin} give \eqref{eq:representation} with $A=K_h W$, $E=K_h W4^{-t}$ and $H_P=W$. Round $\eps/(128bK_h W)$ down to a power of two $\eta$ and take $t=\lceil\log(1/\eta)/2\rceil$. Then $4^{-t}\le\eta$. \Cref{lem:match} and \cref{prop:grid} give a bound of $5bK_h W\eta<\eps/16$ in \eqref{eq:grid}. Apply \cref{cor:margin} and the cost calculation following \eqref{eq:common-cost}, now with $\kappa=\poly(1/\eta,\log(2+n))$. Since $K_h\le b$, this proves \eqref{eq:threshold}. For $h=d-1$ and $W=2s+3$ its exponent is $O_d(UL^{d-2})$.
\end{proof}

\paragraph{Comparison with global Fourier approximation.}
At a top gate with $m$ children one can approximate each child to $L_2$ error $O(\eps/m)$ and use the parities in the approximate margin. The bound of Tal~\cite[Theorem~2(3)]{Tal} permits
\[
        2^{O_d(\log^{d-2}(2s)\log\log(4s)\log(2m/\eps))}
\]
Fourier coefficients per child. Their absolute sum is at most the square root of this count by Cauchy--Schwarz. Using the threshold argument of Feldman~\cite{Feldman12} and Arunachalam et al.~\cite{ADGO} gives the same exponential scale for learning. In \eqref{eq:threshold} the corresponding exponent for an AND or OR is $O_d(L^{d-2}\log(2bm/\eps))$. When $m$ is comparable to $s$ this saves the $\log\log(4s)$ factor. When $m$ is small and $\eps$ constant, the additive $\log b$ matters.

%% file: sections/sparse.tex
\section{An alternative with explicit clauses}\label{sec:sparse}

We give a version of \cref{lem:describe} that bounds the full length of each CNF. It is independent of the conditional-probability construction. For polynomial-size circuits at inverse-polynomial realizable error, substituting this lemma for \cref{lem:describe} in \cref{lem:reduce} permits $D=\Theta(\log L/\log\log L)$ for large $L$ while keeping the same upper bound on the work per line. Here one uses the explicit length bound below as $k$ and takes the constant in $D$ small enough that $k=O(L^{1/8}u)$.

The idea is to find a group of clauses with a large common part and branch on whether that part is true. This replaces the group by shorter clauses in each branch. We use the sparsification method of Impagliazzo, Paturi, and Zane~\cite{IPZ}, with the priorities of Calabro, Impagliazzo, and Paturi~\cite{CIP} and disjoint branching as in Dell et al.~\cite{DHM}. Our presentation of the branching rule and insertion counts follows the counting algorithm of OpenAI~\cite[Appendix~A]{OAI}. We change the thresholds and the stopping rule. A probability estimate, using the signed-literal argument of Wu and Peng~\cite[Lemma~13]{WP}, replaces a count in terms of the ambient dimension. The learner never needs to decide whether a given formula has a satisfying assignment.

\begin{lemma}[Disjoint approximation]\label{lem:sparse}
For integers $D\ge1$ and $u\ge 1024D^2$, every width-$D$ CNF indicator $C$, with no restriction on the number of variables or clauses, has an underapproximation
\[
        C'=\sum_{\ell=1}^m C_\ell\le C,\qquad
        \E(C-C')\le 2^{-u},\qquad m\le 2^u.
\]
The summands have disjoint supports, and each is a width-$D$ CNF of length at most $128D^3 M^{D-1}u=2^{O(D\log(2D))}u$, where $M=(16D)^8$.
\end{lemma}

\begin{proof}
The constant cases are immediate. Put
\[
         \theta_0=1,\qquad \theta_j=M^j/(8D)\quad (j\ge1).
\]
Regard each clause as a set of literals. Delete tautologies, repetitions and clauses containing a smaller clause, so the remaining clauses form an antichain (none contains another). Keep single-literal clauses without substituting their values. At any node of the recursion, drop the node if the fraction of satisfying assignments is less than $2^{-2u}$, under the uniform measure on the original cube. This is an existence argument; the learner never executes the recursion. At all other nodes apply the following rule.

Choose the smallest width $c$ at which some nonempty proper subclause $H$ of a clause occurs in at least $\theta_{c-|H|}$ width-$c$ clauses. At that width maximize $|H|$ and break remaining ties deterministically. If there is no choice, output the node. Write the selected clauses as $H\cup P_a$ for all such extensions, where $P_a$ is the part outside $H$. Let $j=c-|H|$, and let $G$ be the rest of the formula. The children are
\[
        G\wedge H,\qquad
        G\wedge\bigwedge_a P_a\wedge
                   \bigwedge_{\ell\in H}\{\neg\ell\}.
\]
They partition the parent according to the truth value of $H$. Restore the antichain in each child. In the first child the clause $H$ is new. In the second all $P_a$ are new and remain present: an old clause contained in one would have been contained in its parent, and the new units use different variables from the $P_a$. Each removed old clause contains a newly inserted strict subset.

\paragraph{Marked clauses.}
Mark a clause when inserted by branching; original clauses have no marks. For $1\le i<j<D$, any fixed $i$-set of literals is contained in fewer than $2\theta_{j-i}$ current marked clauses of width $j$. Indeed, immediately before insertions of width $j$, the smallest-width priority gives fewer than $\theta_{j-i}$ such clauses even without the mark requirement. In the second child, new clauses $P_a$ containing the $i$-set correspond to parent clauses extending $H$ by this set. Maximality of $|H|$ bounds their number by less than $\theta_{j-i}$. A first child inserts just one clause. Deletions only reduce counts. This proves the assertion by induction.

\paragraph{Using the acceptance probability.}
At a node not dropped, take the family of live marked clauses of one width $j$. We claim its size $L_j$ satisfies
\[
          L_j\le 128j\theta_{j-1}u.
\]
The probability of avoiding all their falsifying patterns is at least $2^{-2u}$. Replace the two complementary literal indicators for each variable by independent fair bits. This can only increase the avoidance probability: with everything else fixed, avoidance is either impossible or requires zero, one or both of the two indicators to vanish. Only the last case changes, from zero to $1/4$.

In this independent model the patterns are increasing events. For each pattern $E$ the sum, over patterns sharing a literal with $E$, of their probabilities conditional on $E$, including $E$ itself, is at most
\[
      1+2\sum_{i=1}^{j-1}\binom ji \theta_{j-i}2^{i-j}
             \le B_j:=5j\theta_{j-1}2^{1-j}.
\]
Group by the exact intersection of literals and use the marked bound. For $j\ge2$ the sum after the initial $1$ is at most $2j\theta_{j-1}2^{1-j}(1+2/M)^{j-1}$; the case $j=1$ is direct.

Activate each pattern independently with probability $1/(2B_j)$. In any ordering, conditional on avoiding earlier activated patterns, the probability of an activated hit at $E$ is at least $2^{-j}/(4B_j)$. Indeed, first condition on avoiding the earlier nonneighbors, those sharing no literal with $E$. This leaves the hit probability $2^{-j}/(2B_j)$ unchanged. Given the activated hit, the remaining bits still have product law before imposing these nonneighbor avoidances. A decreasing event cannot increase the probability of an increasing one under product measure (induct on the last bit and use the opposite monotonicities of the two conditional means). Hence the probability of any earlier activated neighbor hit is at most $1/2$ by the union bound. Dividing by the chance of avoiding the earlier neighbors, at most one, gives the claim. Multiplication yields
\[
       2^{-2u}\le\Pr[\text{no activated hit}]
                 \le \exp(-L_j2^{-j}/(4B_j)).
\]
This implies the asserted bound. At an output node the same argument applies to \emph{all} clauses at each width $1\le j\le D$, because no branching rule applies. The resulting length is at most $\sum_{j=1}^D128j^2\theta_{j-1}u\le128D^3 M^{D-1}u$.

For a path ending at a node not dropped, let $T_j$ count all width-$j$ insertions on it, including clauses later deleted. Charge each deleted marked clause to an inserted strict subset. The marked-clause bound just proved gives
\[
        T_j\le L_j+2\sum_{i<j} \theta_{j-i}T_i
             \le 1024j\theta_{j-1}u \qquad(1\le j<D).
\]
Indeed $T_1=L_1\le128u$. For $2\le i<j$ we have $\theta_{j-i}\theta_{i-1}=\theta_{j-1}/(8D)$. After division by $\theta_{j-1}u$ the inductive bound is thus $128j+256+(256/D)\sum_{i=2}^{j-1}i\le1024j$. This is the reason for the divisor $8D$ in the thresholds.

\paragraph{Counting the paths.}
Each branch inserts at least one clause, and every second-child choice inserts at least $\theta_j$ clauses of some width $j\ge1$. Thus a path to a node not dropped has length at most $L=(2M)^{D+1}u$ with at most $q=2^{14}D^2u/M$ second-child choices: use $\sum_{j<D}T_j$ and $\sum_{j<D} T_j/\theta_j$, respectively. This also proves termination. Encode a leaf, including a dropped one, by its sequence of choices padded with first-child choices to length $L+1$. Prefix-freeness makes this injective. The final edge can add one second-child choice, so the number of leaves is at most
\[
       \sum_{j\le q+1}\binom{L+1}{j}
       \le \left(\frac{e(L+1)}{q+1}\right)^{q+1}.
\]
Here $1+q\le(L+1)/2$; the bound also follows by evaluating the binomial expansion at $(q+1)/(L+1)$. The log of the base is at most $3+(D+1)\log(2M)+\log M\le 256D^2$. Hence the log count is at most $256D^2(1+2^{14}D^2u/M)\le u$. Summing $2^{-2u}$ over all dropped leaves proves the error bound.
\end{proof}

%% file: sections/grid-size.tex
\section{Lower bound on grid size at inverse-polynomial error}\label[appendix]{app:grid-size}

How small can we make the grid by changing the number of blocks or improving the line procedure? We keep the argument of \cref{prop:grid}: represent the comparator on a random line by a weighted sum of tests, match each correlation to within $\eta$, and add the resulting error bounds over the $b$ directions. For a sign comparator $C$, we ask only that the right-hand side of \eqref{eq:grid} be at most $\eps$:
\begin{equation}\label{eq:grid-budget}
                 b(\eta A+2E+2\eta)\le\eps .
\end{equation}
The agnostic learner asks for the smaller error $O(\eps^3)$ and also controls the potential. We impose neither additional requirement here.

\begin{proposition}\label{prop:grid-size}
Fix constants $\alpha,c>0$ and let $\eps=n^{-\alpha}$. For all sufficiently large $n$ there is a DNF with at most $n$ terms on $n$ bits, with sign $C$, for which the following holds. Suppose the grid of \cref{prop:grid} satisfies \eqref{eq:representation} and \eqref{eq:match} with $P=C$, and \eqref{eq:grid-budget} holds. Assume each dictionary includes the constant $1$ and every test in \eqref{eq:representation} has the form $\chi_S q$, where $S$ is arbitrary and $q$ is a bounded function of at most $k\le(\log n)^c$ bits. Then with probability $1-o(1)$ the full grid contains $n^{\Omega_{\alpha,c}(\log n/\log\log n)}$ distinct points.
\end{proposition}

This covers the description tests in \eqref{eq:agnostic-params}, where $k=O_\alpha((\log n)^{9/8})$ for $s=n$, and also permits parities of any length. The lower bound concerns the sufficient condition \eqref{eq:grid-budget}. The functions we use to test the representations on different lines need not be restrictions of a single labeling.

\begin{proof}
Put
\[
     t=\left\lfloor\frac{\min\{\log n,\log(1/\eps)\}}{12}\right\rfloor,
     \qquad m=2^{10t}.
\]
Take $t$ groups of $m$ terms each. Each term is a conjunction of $10t$ positive literals, and all $10t^2m\le n$ variables are distinct. Let $C$ be the sign of the OR of all these terms. In each group the expected number of satisfied terms is one. The DNF is false exactly when every group has no satisfied term.

\paragraph{Number of blocks versus accuracy on a line.}
Write $\ell=\log(1/\eta)$ and let $\mu=10t/b$ be the expected number of free bits in a term on a random line. We first show
\begin{equation}\label{eq:grid-precision}
                  b\ell=\Omega_{\alpha,c}(t^2/\log t).
\end{equation}
By \eqref{eq:grid-budget}, $\ell\ge\log(1/\eps)\ge12t$. If $\mu\le 8+4\log(1+2k)$, then $b=\Omega_{\alpha,c}(t/\log t)$ and we are done. Suppose henceforth that $\mu>8+4\log(1+2k)$. We will construct a bounded function on each line whose correlation with the restricted DNF is appreciable on average, but whose correlation with every test is small on every line.

\paragraph{One group.}
Write $\sigma$ for the random restriction with free probability $1/b$. For a fixed $\sigma$, call a term wide if at least $\mu/2$ of its bits are free. In one group let $F$ indicate that no term is satisfied, and let $F'$ indicate that no wide term is satisfied. Center $F'$ on the line by putting $h=F'-\E_{\rm free}F'$. Since $F=1$ implies $F'=1$, we have
\[
     \ip{F}{h}=(\E_{\rm free}F)(1-\E_{\rm free}F')
        =\prod_{i=1}^m(1-p_i)\left(1-\prod_{i=1}^m(1-p_i')\right),
\]
where $p_i$ is the probability that term $i$ is satisfied on the line, and $p_i'=p_i$ for a wide term and zero otherwise.

We can sample the restriction by drawing a uniform input and then independently hiding each bit with probability $1/b$. Thus $\E_\sigma p_i=1/m$ and
\[
   \E_\sigma p_i'=\frac1m\Pr[\operatorname{Bin}(10t,1/b)\ge\mu/2]
                   \ge\frac{1}{2m},
\]
by Chebyshev's inequality since the variance is at most $\mu$ and $\mu>8$. A wide term is satisfied with probability at most $2^{-\mu/2}$, so $a:=\E_\sigma[(1-p_i)p_i']\ge1/(4m)$. Independence across terms gives
\[
   \E_\sigma\ip{F}{h}
    =(1-1/m)^m-(1-1/m-a)^m
    \ge \tfrac14(1-e^{-1/4})\ge 1/32 .
\]

\paragraph{All groups.}
For each group $G$ write $F_G,F'_G,h_G$ for the functions just constructed and put $Z=\prod_G h_G$. Then $|Z|\le1$ and $\E_{\rm free}Z=0$. Since $C|_\sigma=1-2\prod_G F_G$, independence across groups yields
\begin{equation}\label{eq:grid-witness}
   \E_\sigma|\ip{C|_\sigma}{Z}|
      =2\prod_G\E_\sigma\ip{F_G}{h_G}\ge 2\cdot32^{-t}.
\end{equation}

\paragraph{Correlation with a test.}
Fix the line and a test $\chi_S q$. Let $T$ be the set of at most $k$ bits read by $q$. In group $G$, omit from $F'_G$ all wide terms meeting $T$ and center the resulting indicator to obtain $\widetilde h_G$. We omit at most $k$ terms since their variables are disjoint. By a union bound, the indicator changes on a fraction at most $k2^{-\mu/2}$ of the line, so $\|h_G-\widetilde h_G\|_1\le 2k2^{-\mu/2}$.

Every Fourier coefficient of $\widetilde h_G$ has magnitude at most $2^{-\mu/2}$. Indeed, the constant coefficient vanishes. A nonconstant coefficient of the product of the remaining disjoint factors uses a nonconstant coefficient of at least one factor. For the complement of a term this has magnitude at most the probability of satisfying the term. Write $S_G$ for the bits of $S$ in group $G$. Since $\widetilde h_G$ uses no bits of $T$, the conditional mean of $\widetilde h_G\chi_{S_G}$ given $x_T$ is, up to sign, the Fourier coefficient of $\widetilde h_G$ at $S_G\setminus T$. Hence
\[
    \big\|\E_{\rm free}[h_G\chi_{S_G}\mid x_T]\big\|_1
      \le \|h_G-\widetilde h_G\|_1+2^{-\mu/2}
      \le (1+2k)2^{-\mu/2}.
\]
The conditional means multiply across groups, and their $L_1$ norms multiply since they depend on disjoint sets of conditioned bits. Bits outside the groups contribute a factor of magnitude at most one. Using $|q|\le1$ gives
\[
    |\ip{Z}{\chi_S q}|
       \le \big\|\E_{\rm free}[Z\chi_S\mid x_T]\big\|_1
       \le \big((1+2k)2^{-\mu/2}\big)^t\le 2^{-t\mu/4}.
\]
Taking the inner product of \eqref{eq:representation} with $Z$ and applying \eqref{eq:grid-witness} gives
\[
            2\cdot32^{-t}\le E+A2^{-t\mu/4}.
\]
Since $E\le\eps\le2^{-12t}$, we must have $A\ge 2^{t(\mu/4-5)}$. Now $\eta A\le\eps$ forces $\ell\ge t(\mu/4+7)$. Thus $b\ell\ge bt\mu/4=5t^2/2$, proving \eqref{eq:grid-precision}.

\paragraph{Counting distinct grid points.}
Even the constant test requires enough samples to estimate the mean. Fix the partition and put $d_j=\min\{|B_j|,\lfloor\ell\rfloor-2\}$. Split the assignments to block $B_j$ into $2^{d_j}$ equal cells by fixing its first $d_j$ bits. Each cell has measure at least $4\eta$. Compare the zero function with the indicator of one cell, using the same tape. If the list misses that cell, the outputs coincide, so at least one output mean is wrong by more than $\eta$. By \eqref{eq:match} this happens with probability at most $2\eta$. Thus the expected fraction of missed cells is at most $2\eta$. By Markov's inequality and a union bound, with probability at least $1-4b\eta\ge1-2\eps$ every list meets more than half its cells. It then contains at least $2^{d_j/2}$ distinct assignments, including when $d_j=0$ or $1$.

Finally, group the $b$ blocks as evenly as possible into $J=\min\{b,t\}$ collections. Each bit independently lands in any given collection with probability at least $1/(2J)$. By a Chernoff bound and a union bound, with probability $1-o(1)$ every collection has at least $t^2$ bits. Merging blocks can only decrease the sum of their sizes truncated at $\lfloor\ell\rfloor-2$. Thus the number $N$ of distinct points in the full product satisfies
\[
    \log N\ge \tfrac12\sum_j d_j
       \ge \tfrac J2\min\{t^2,\lfloor\ell\rfloor-2\}
       =\Omega_{\alpha,c}(t^2/\log t),
\]
using $\ell\ge12t$ when $b\ge t$ and \eqref{eq:grid-precision} otherwise. Since $t=\Theta_\alpha(\log n)$, this proves the claim.
\end{proof}

%% file: optimality/fourier-lower-bound.tex
\section{A lower bound for global Fourier approximation}\label[appendix]{app:global-fourier}

The argument in \cref{sec:mansour} uses Fourier concentration to bound the sum $M$ of the absolute coefficients of a global approximation. That argument uses an average absolute error tolerance of $\eps/2$, while GKK~\cite[Theorem~16]{GKK} allow $2\eps/3$. We show that $M$ must be large even if we allow arbitrary coefficients and relax the tolerance to $2\eps$. We adapt the construction in \cref{app:grid-size} to obtain a monotone read-once DNF and deterministic labels for the agnostic lower bounds below. At the end we derive the general DNF bound from De et al.~\cite{DETT}. Related lower bounds concern the Fourier sparsity of Tribes~\cite{LT} and the use of small-bias distributions to hit read-once CNFs~\cite{BN}.

\begin{proposition}
\label{prop:global-fourier}
Fix $a>0$. For all sufficiently large $n$ and every
$n^{-a}\le\eps\le 1/8$, there is a monotone read-once DNF with at most
$n$ terms on $n$ bits, with sign $C$, such that every real function
$P$ satisfying $\E_x|C(x)-P(x)|\le 2\eps$ under the uniform distribution has
\[
  \sum_S |\widehat P(S)|\ge n^{\Omega(\log(1/\eps))}.
\]
\end{proposition}

\begin{proof}
We construct labels $Y$ that correlate with $C$ but have very small
correlation with every parity. Let
\[
  t=\lfloor\log(1/\eps)\rfloor-2,\qquad
  w=\lfloor\log(n/\log^3 n)\rfloor,\qquad p=2^{-w}.
\]
Form $t$ groups of $m$ terms each, where $m$ is the largest integer
such that $q=(1-p)^m\ge 1/2$. Each term is a conjunction of $w$
positive literals, with all variables distinct across all terms.
Since $m\le 2^w$ and $t\le a\log n$, we use $tmw\le an/\log n\le n$
variables. Let $F_j$ indicate that no term in group $j$ is satisfied,
so $\E F_j=q$.
The sign of the disjunction of all the terms and our choice of labels are
\[
  C=1-2\prod_{j=1}^t F_j,
  \qquad
  Y=-\prod_{j=1}^t(2F_j-1).
\]
Each group is nearly balanced. Indeed, $q(1-p)<1/2$, so
$0\le 2q-1<p/(1-p)\le 2p$. On its $w$ bits, a term is the indicator
of a single assignment, so every nonconstant Fourier coefficient of
its complement has magnitude $p$. Since the terms use disjoint sets
of variables, the Fourier coefficients of $F_j$ factor over the terms.
On the group's bits each nonconstant coefficient has at least one
factor of magnitude $p$, and the others have magnitude at most one. Thus
every coefficient of $2F_j-1$, including the constant one, has magnitude
at most $2p$. The groups also use disjoint variables, so
$\|\widehat Y\|_\infty\le(2p)^t$.

Independence gives $\E Y=-(2q-1)^t$, and $Y=-1$ whenever all the $F_j$ equal one. Hence
\[
  \ip{C}{Y}=2q^t-(2q-1)^t\ge q^t\ge 2^{-t}\ge 4\eps.
\]
Since $|Y|=1$, the approximation guarantee and Parseval's identity give
\[
  2\eps\le \ip{C}{Y}-\E|C-P|\le \ip{P}{Y}
  =\sum_S\widehat P(S)\widehat Y(S)
  \le (2p)^t\sum_S|\widehat P(S)|.
\]
Thus $\sum_S|\widehat P(S)|\ge 2\eps\cdot 2^{(w-1)t}\ge 2^{(w-2)t-2}$,
since $\log(1/\eps)<t+3$. The claim follows from $w=\Theta(\log n)$
and $t=\Theta(\log(1/\eps))$.
\end{proof}

\paragraph{Fourier concentration.}
Let $N_\zeta(C)$ be the minimum number of Fourier coefficients that capture at least
$1-\zeta$ of the Fourier mass of $C$. Projecting onto these coefficients
gives mean absolute error at most $\sqrt{\zeta}$ and sum of absolute
coefficients at most $\sqrt{N_\zeta(C)}$. Taking $\zeta=4\eps^2$,
\cref{prop:global-fourier} gives $N_\zeta(C)\ge n^{\Omega(\log(1/\zeta))}$.
This lower bound also holds for the same $C$ at the smaller tail
$\eps^2/4$ used in \cref{sec:mansour}.

\paragraph{Agnostic regression.}
A learner might fit the labels directly. Suppose only that the score $P$
satisfies $\E|Y-P|\le\E|Y-C|+2\eps$. Since $|Y-P|\ge 1-YP$
and $|Y-C|=1-YC$, we again have $\ip{P}{Y}\ge\ip{C}{Y}-2\eps\ge 2\eps$.
Thus the same lower bound on the sum of absolute coefficients applies.
In this case $\E|P|\le 1+\E|Y-P|\le 2-2\eps$, while in
\cref{prop:global-fourier} we have $\E|P|\le 1+2\eps$. In either case
$|\widehat P(S)|\le\E|P|\le 2$ for every $S$, so at least
$n^{\Omega(\log(1/\eps))}$ coefficients must be nonzero.

Consequently, even with arbitrary coefficients, explicitly listing the
parities takes $n^{\Omega(\log\log n)}$ time for $\eps=1/\log n$ and
$n^{\Omega(\log n)}$ time for $\eps=1/n$ in the worst case.
For $s=n$ and constant confidence, \cref{thm:dnf} achieves polynomial
time and $n^{O(\log n/\log\log n)}$ time, respectively.

\paragraph{Access only to large Fourier coefficients.}
Suppose a learner's only information about the labels is the list of
their Fourier coefficients of magnitude at least $\tau>(2p)^t$.
Consider the translates $Y_z(x)=Y(x\oplus z)$ and $C_z(x)=C(x\oplus z)$.
Each $C_z$ is a read-once DNF sign, allowing negated literals. Since
$\widehat{Y_z}(S)=\chi_S(z)\widehat Y(S)$, every $Y_z$ gives the same
empty list. By \eqref{eq:risk-correlation}, any sign hypothesis $H$
within $\eps$ of the optimal DNF error must satisfy
$\ip{H}{Y_z}\ge\ip{C_z}{Y_z}-2\eps\ge 2\eps$.
Yet for fixed $H$ and uniform $z$, orthogonality gives
\[
  \E_z\ip{H}{Y_z}^2
  =\sum_S\widehat H(S)^2\widehat Y(S)^2\le (2p)^{2t}.
\]
The learner's output is independent of $z$, so by Markov's inequality
its success probability averaged over $z$ and its own randomness is at
most $(2p)^{2t}/(4\eps^2)=o(1)$.

These bounds leave open other uses of Fourier analysis, including
implicit representations and procedures that query the labels on
restrictions. The lower bound on the number of parities need not hold
if we control only the classification error of $\sgn(P)$. Indeed,
subtracting $1/2$ from the sum of the term indicators gives a score
of sign $C$ with at most $1+tm2^w\le 1+n^2$ parities.

\paragraph{The general DNF bound from small bias.}
De et al.~\cite[Theorem~5.9]{DETT} construct a DNF that distinguishes a small-bias distribution $D$ from the uniform distribution $U$. To transfer their bound to approximations measured under $U$, we use a property of their particular construction: $D(x)\le 2U(x)$ for every $x$.

For $n,\eps$ as in \cref{prop:global-fourier}, take $r=\lfloor\tfrac12\log(1/(2\eps))\rfloor$ disjoint blocks of $\ell=\lfloor\tfrac12\log n\rfloor$ bits and ignore the remaining bits. Let $C_0$ be $+1$ if some block has Hamming weight nonzero modulo three and $-1$ otherwise. Listing the accepting assignments of each block gives a DNF with at most $r2^\ell\le n$ terms since $r=O(\log n)$. This DNF uses negations and repeats variables across terms.

Condition $U$ on the total weight of the $r\ell$ bits being nonzero modulo three to obtain $D$. Given all but one of these bits, at least one choice of the last bit satisfies the condition. Thus the event has probability at least $1/2$, giving $D\le 2U$ and hence $|Z|\le1$ for $Z(x)=D(x)/U(x)-1$. Under $D$ some block must have weight nonzero modulo three. Under $U$ each block has weight divisible by three with probability at least $1/4$ (expose all but two bits). By independence under $U$,
\[
  \ip{C_0}{Z}=\E_D C_0-\E_U C_0 =2\Pr_U[C_0=-1]\ge 2\cdot4^{-r}\ge4\eps .
\]
Their theorem assumes $r\ge3$, but this calculation also covers $r=1,2$. We have $\widehat Z(\varnothing)=0$ and, for $S\ne\varnothing$, $|\widehat Z(S)|=|\E_D\chi_S|\le2^{-\Omega(r\ell)}$ by~\cite[Lemma~5.8]{DETT} (a parity involving an unused bit has expectation zero). Thus for any $P$ with $\E_U|C_0-P|\le2\eps$, Parseval's identity gives
\[
  2\eps\le\ip{C_0}{Z}-\E_U|C_0-P|\le\ip{P}{Z} \le 2^{-\Omega(r\ell)}\sum_S|\widehat P(S)|.
\]
This gives the spectral norm bound $\sum_S|\widehat P(S)|\ge 2\eps\cdot 2^{\Omega(r\ell)}=n^{\Omega(\log(1/\eps))}$, since $2\eps>4^{-(r+1)}$, $r=\Theta(\log(1/\eps))$ and $\ell=\Theta(\log n)$.